\documentclass[amsmath,floatfix,nofootinbib,notitlepage,prd,superscriptaddress,twocolumn]{revtex4-2}

\usepackage[T1]{fontenc}
\usepackage[usenames,dvipsnames]{xcolor}
\usepackage{aas_macros,graphicx,hyperref,orcidlink}
\usepackage{amsfonts,amssymb}
\usepackage{float}
\usepackage{multirow}
\usepackage{mathrsfs}
\usepackage[normalem]{ulem}
\allowdisplaybreaks
\numberwithin{equation}{section}

\makeatletter
\renewcommand*{\@textcolor}[3]{%
  \protect\leavevmode
  \begingroup
    \color#1{#2}#3%
  \endgroup
}
\makeatother

\begin{document}

\title{Polarized Black Hole Movies with Tunable Temporal Accuracy}

\author{Pedro Naethe Motta\,\orcidlink{0000-0002-9318-9329}}
\affiliation{Instituto de Astronomia, Geof\'{\i}sica e Ci\^encias Atmosf\'ericas, Universidade de S\~ao Paulo, S\~ao Paulo, SP 05508-090, Brazil.}
\affiliation{Black Hole Initiative at Harvard University, 20 Garden Street, Cambridge, MA 02138, USA}
\email{pedronaethemotta@usp.br}

\author{Barbora Bezd\v{e}kov\'{a}\,\orcidlink{0000-0002-8599-4483}}
\affiliation{Department of Physics, Faculty of Natural Sciences, University of Haifa, Haifa 3498838, Israel}
\affiliation{Haifa Research Center for Theoretical Physics and Astrophysics, University of Haifa, Haifa 3498838, Israel}

\author{Daniel~Rojas-Paternina\,\orcidlink{0009-0004-4913-8710}}
\affiliation{Department of Physics, Fudan University, Shanghai, China}

\author{Shahar Hadar\,\orcidlink{0000-0002-6960-0704}} 
\affiliation{Department of Physics, Faculty of Natural Sciences, University of Haifa, Haifa 3498838, Israel}
\affiliation{Haifa Research Center for Theoretical Physics and Astrophysics, University of Haifa, Haifa 3498838, Israel}

\author{Alejandro C\'ardenas-Avenda\~no\,\orcidlink{0000-0001-9528-1826}}
\affiliation{Department of Physics, Wake Forest University, Winston-Salem, North Carolina 27109, USA}

\begin{abstract}
Strong lensing makes black hole images time-dependent: photons reaching the image together can leave the plasma at different times. Fast-light ray tracing assigns a single emission time to the image, discarding these delays, whereas slow light retains them but requires closely spaced snapshots. Brisk light, loads, for each lensing band, only snapshots spanning a time window containing a fraction $p$ of its crossing times. Each integration step retains its own emission time, so $p=1$ recovers slow light. We implement brisk light for GRMHD snapshots in the differentiable ray-tracing code \texttt{Jipole} and compare the three prescriptions using a magnetically arrested simulation scaled to Sgr~A* at 230~GHz, viewed at $30^\circ$ and $80^\circ$. Image error relative to slow light decreases monotonically with $p$. At $p=0.6$, the mean normalized mean square error (NMSE) is $0.048$ at $30^\circ$ and $8.6\times10^{-5}$ at $80^\circ$, compared with $0.17$ for fast light. Even at $p=0$, brisk light reproduces image morphology better than fast light but overestimates mean flux by up to $\simeq 3\%$. Linear polarization also benefits from increasing $p$, with a monotonic decrease in NMSE at $30^\circ$. At $80^\circ$, the NMSE remains near $2$ up to $p=0.6$, where it drops to $\simeq 0.1$. We attribute this delayed improvement to larger Faraday depth at higher inclination. At $30^\circ$, brisk-light movies largely retain lensing-echo lags in their two-point correlations for all $p$, whereas fast light recovers only echo positions. Brisk-light frames cost about as much to compute as fast-light frames, independent of $p$, and roughly half as much as slow-light frames. Memory requirements increase with $p$ and the spread of delays. Brisk light thus offers tunable temporal accuracy while retaining the per-frame computational cost of fast light, on which current model libraries rely.
\end{abstract}

\maketitle

\vspace{-2em}

\section{Introduction}
The Event Horizon Telescope (EHT) has imaged the supermassive black holes M87* and Sgr~A* \citep{EHTM87Paper5, EHTSgrAPaper5}, and its polarized images give access to the structure of the magnetic field near the event horizon \citep{EHTC_VIII}. Future space-based extensions of millimeter very-long-baseline interferometry (VLBI), such as the Black Hole Explorer (BHEX), are designed to access the first photon ring and to exploit its strong-field geometry \citep{Johnson:2024BHEXVision, Lupsasca:2024BHEXPhotonRing}, which makes these projects relevant for future studies of gravity in the strong-field regime. To interpret these observations it is necessary to compare them with synthetic images, and the EHT does so using large libraries of models based on general relativistic magnetohydrodynamic (GRMHD) simulations \citep{Wong_2022}.
 
Producing a synthetic image from a GRMHD simulation involves three steps. First, the simulation provides the properties of the plasma around the black hole. Second, during post-processing, null geodesics are traced backwards from the observer's screen, and the radiative transfer equation is integrated along each geodesic to obtain the Stokes vector received by the observer. This general relativistic radiative transfer (GRRT) step is implemented in several codes, such as \texttt{Jipole} \citep{Naethe_Motta_2025, Naethe_Motta_2026}, \texttt{ipole} \citep{Monika_2018}, \texttt{grtrans} \citep{Dexter_2016}, \texttt{RAPTOR} \citep{Bronzwaer_2018}, \texttt{KPolaris} \citep{Zhang_2026} and \texttt{Blacklight} \citep{White_2022}, and the these steps together form pipelines such as \texttt{PATOKA} \citep{Wong_2022}. In practice, many of these workflows compute each image from a single snapshot of the fluid, an approximation known as fast light, which has been used in some EHT model comparisons for both M87* and Sgr~A* \citep{EHTM87Paper5, EHTSgrAPaper5}.
 
The most rigorous way to compute these images is the slow-light prescription. In it, photon propagation is followed through the time-evolving plasma, with each photon sampling the fluid properties along its trajectory at the corresponding times. Consequently, this requires the GRMHD output at closely spaced times, together with interpolation between them and larger storage and throughput demands, so its computational cost is high. Fast light, in contrast, evaluates all the rays of a frame at one single emission time. This has a much lower cost, but it erases the relative timing between photons that follow different paths, and therefore loses temporal information about the black hole \citep{Tsunetoe_2026}. How much this matters depends on how much the source changes during the range of emission times present in an image. For a particular two-dimensional GRMHD setup, the integrated light curves of fast and slow light differ by less than about five percent \citep{Bronzwaer_2018}. In contrast, for a semi-analytic model with equatorial emission, the relative $L^1$ and $L^2$ differences between the standardized light curves reach values of order $30$--$45\%$ at an observer inclination of $\theta_o = 60^\circ$ \citep{Rojas_Paternina_2026}.
 
Brisk light \citep{Rojas_Paternina_2026} is an intermediate prescription that keeps part of the temporal information of slow light at a lower cost, since it reduces the temporal range of the source that has to be loaded and interpolated. It uses the same geodesics, redshift factors and radiative transfer as slow light, and it only changes the time at which the plasma is sampled. In the original formulation of the brisk-light prescription, the photons were grouped by lensing band, and the emission times of each band were clipped to its dominant interval, the modal highest-density interval (HDI) that encloses a probability mass $p$. The limit $p=0$ assigns a single representative time to each band, unlike fast light, which assigns a single emission time to the entire image, while $p=1$ recovers slow light. In this way, brisk light keeps the relative delay between the direct and the lensed emission, which fast light erases. Brisk light was first introduced and tested using equatorial semi-analytic emission, combining \texttt{AART} ray tracing \citep{CardenasAvendano_2022} with source movies generated by \texttt{inoisy} \citep{Lee:2021inoisy}. Its evaluation in numerical GRMHD simulations, and in observables beyond the integrated flux, was left for future work.
 
In this work we integrate brisk light into \texttt{Jipole}, a differentiable radiative transfer code written in Julia and based on \texttt{ipole} \citep{Naethe_Motta_2025, Naethe_Motta_2026}, and test it on a GRMHD simulation, in which the emitting plasma is not confined to the equatorial plane. For GRMHD snapshots, we adapt the original construction, where the window of each band only selects which snapshots are loaded, and every integration step is evaluated at its own time from the loaded snapshots (Section~\ref{sec:brisklight}). We compare brisk light with fast and slow light on a magnetically arrested disk (MAD) simulation computed with \texttt{KHARMA} \citep{Prather_2024}, imaged at 230~GHz at observer inclinations of $\theta_o = 30^\circ$ and $80^\circ$, and extend the comparison to polarization, which previous work did not address.

The rest of this work is organized as follows. In Section~\ref{sec:governing_equations}, we present the polarized radiative transfer methods in \texttt{Jipole}, our adaptation of brisk light to GRMHD snapshots, and the simulation and imaging setup. In Section~\ref{sec:comparison}, we verify that brisk light with $p = 1$ reproduces slow light and compare fast, slow and brisk light frame by frame, in light curves, total-intensity images and polarization. In Section~\ref{sec:benchmark}, we compare the computational cost of the three prescriptions in time and memory. In Section~\ref{sec:correlations}, we assess how well brisk light retains the lensing echoes in the two-point correlations of the movies, using the analysis of Refs.~\citep{Bezd_kov__2026, bezděková_2026}. Finally, in Section~\ref{sec:conclusions}, we discuss the implications and limits of our results and future work.

\section{Methods}
\label{sec:governing_equations}

In this section, we briefly describe the relevant equations solved to generate black hole images within \texttt{Jipole}~\citep{Naethe_Motta_2025, Naethe_Motta_2026}. We compute the photon path by solving the following first-order system
\begin{gather}
    \frac{dx^\mu}{d\lambda} = k^\mu,
    \label{eq:geo_eq1}
    \\
    \frac{dk^\mu}{d\lambda} = - \Gamma^\mu_{\alpha \beta} k^\alpha k^\beta,
    \label{eq:geo_eq2}
\end{gather}
where $x^\mu$ and $k^\mu$ are the four-position and four-momentum of the photon, $\lambda$ is the affine parameter, and $\Gamma^\mu_{\alpha \beta}$ are the Christoffel symbols.

Along the trajectory, the intensity of the light changes due to emission and absorption, following the covariant time-independent radiative transfer equation
\begin{equation}
    \frac{d}{d\lambda}\left(\frac{I_\nu}{\nu^3}\right) = \left(\frac{j_\nu}{\nu^2}\right) - (\nu\alpha_\nu) \left(\frac{I_{\nu}}{\nu^3}\right),
    \label{eq:rad_transf}
\end{equation}
where $I_{\nu}$ is the intensity of the light, $\nu$ is the frequency, $j_{\nu}$ is the frequency-dependent emissivity, $\alpha_{\nu}$ is the frequency-dependent absorption, and quantities inside parentheses are invariant. 

In \texttt{Jipole}, the pin-hole camera is set in a user-defined position in space. From each pixel, we solve Eqs.~\eqref{eq:geo_eq1} and~\eqref{eq:geo_eq2} backwards to obtain the light ray, either until it reaches $r < r_{\rm horizon} + 10^{-4}$ or until, moving away from the black hole, it reaches $r > r_{\rm out} = 100\,r_g$. Here $r_g = GM_{\rm BH}/c^2$ is the gravitational radius, where $G$ is the gravitational constant and $c$ is the speed of light, and we quote times in units of $r_g/c = GM_{\rm BH}/c^3$. Once the photon's path is calculated, we integrate Eq.~\eqref{eq:rad_transf} forward in time, until it reaches the camera, leading to a final image at the camera location.

\subsection{Polarized Radiative Transfer}

Synchrotron light emitted near the event horizon of a black hole is intrinsically polarized due to the interaction of high-energy electrons with the strong magnetic fields present in the hot plasma flows. To account for full linear and circular polarization, the scalar intensity $I_\nu$ in Eq.~\eqref{eq:rad_transf} is generalized to the Stokes vector $(I_\nu, Q_\nu, U_\nu, V_\nu)$. The vector components represent the total intensity, linear polarization in the two perpendicular axes, and circular polarization of the radiation field, respectively.

The non relativistic radiative transfer equation is then generalized to
\begin{equation}
    \frac{d}{ds}
    \begin{pmatrix}
        I_\nu \\
        Q_\nu \\
        U_\nu \\
        V_\nu
    \end{pmatrix}
    =
    \begin{pmatrix}
        j_{\nu,I} \\
        j_{\nu,Q} \\
        j_{\nu,U} \\
        j_{\nu,V}
    \end{pmatrix}
    -
    \begin{pmatrix}
        \alpha_{\nu,I} & \alpha_{\nu,Q} & \alpha_{\nu,U} & \alpha_{\nu,V} \\
        \alpha_{\nu,Q} & \alpha_{\nu,I} & \rho_{\nu,V} & -\rho_{\nu,U} \\
        \alpha_{\nu,U} & -\rho_{\nu,V} & \alpha_{\nu,I} & \rho_{\nu,Q} \\
        \alpha_{\nu,V} & \rho_{\nu,U} & -\rho_{\nu,Q} & \alpha_{\nu,I}
    \end{pmatrix}
    \begin{pmatrix}
        I_\nu \\
        Q_\nu \\
        U_\nu \\
        V_\nu
    \end{pmatrix},
    \label{eq:polarized_rad_transf}
\end{equation}
where the different $\rho_\nu$ are the Faraday rotativities. The generalization of this equation to a covariant formalism is not trivial and done in terms of the rank-2, Hermitian, coherency tensor $N^{\alpha\beta}$ \citep{Gammie_2012},
defined as
\begin{equation}
    N^{\alpha\beta} \equiv C \langle a^\alpha_k a^{*\beta}_k \rangle,
    \label{eq:polarization_tensor}
\end{equation}
for which $C$ is a normalization constant and $a_k$ is a Fourier component of the four-vector potential. Mean quantities are represented by the $\langle\rangle$ notation. $N^{\alpha\beta}$ can be associated with the Stokes vector in an orthonormal tetrad chosen such that 
\begin{equation}
\begin{pmatrix}
N^{11} & N^{12} \\
N^{21} & N^{22}
\end{pmatrix}
= \frac{1}{2}
\begin{pmatrix}
I + Q & U - iV \\
U + iV & I - Q
\end{pmatrix}.
\label{eq:N_to_Stokes}
\end{equation}

From these definitions, the covariant polarized transport equation is
\begin{equation}
    k^\mu \nabla_\mu N^{\alpha\beta} = J^{\alpha\beta} + H^{\alpha\beta\gamma\delta} N_{\gamma\delta}.
    \label{eq:cov_polarized_transport}
\end{equation}
Here $\nabla_\mu$ is a covariant derivative, $J^{\alpha\beta}$ is the tensor that represents emissivity, and $H^{\alpha\beta\gamma\delta}$ accounts for absorption and Faraday rotation. Expanding the covariant derivative in a coordinate basis, Eq.~\eqref{eq:cov_polarized_transport} becomes
\begin{equation}
    \frac{dN^{\alpha\beta}}{d\lambda} = -\Gamma^\alpha_{\mu\nu} k^\mu N^{\nu\beta} - \Gamma^\beta_{\mu\nu} k^\mu N^{\alpha\nu} + J^{\alpha\beta} + H^{\alpha\beta\gamma\delta} N_{\gamma\delta}.
    \label{eq:expanded_polarized_transport}
\end{equation}
Here
\begin{equation}
    J^{(a)(b)} = m_A^{(a)(b)} j_A,
    \label{eq:emissivity_tensor_tetrad}
\end{equation}
and
\begin{equation}
    H^{(a)(b)(c)(d)} = \frac{1}{2} m_A^{(a)(b)} M_{AB} m_B^{*(c)(d)}.
    \label{eq:mixtensor_tetrad}
\end{equation}
The connection matrices $m_A^{(a)(b)}$ map between the space-time tensor representation and the conventional four-component Stokes vector space $A, B \in \{I, Q, U, V\}$. Consequently, the plasma emission vector $j_A = (j_I, j_Q, j_U, j_V)^T$ and the $4 \times 4$ absorption and Faraday mixing matrix $M_{AB}$ are mapped directly into the tetrad frame $J^{(a)(b)}$ and $H^{(a)(b)(c)(d)}$ governing the tensor field evolution. We implement this formalism as in \texttt{ipole} and refer the reader to Ref.~\citep{Monika_2018} for details.

\subsection{Emissivities}
\label{sec:emissivities}

For the polarized images, we assume a relativistic thermal (Maxwell-J\"uttner) electron distribution
function and use the fitting formulae of Refs.~\cite{Mahadevan_1996, Dexter_2016} for the thermal synchrotron emissivities. First, we define the characteristic frequency
\begin{equation}
\nu_s = \frac{3 e B \sin\theta_B}{4\pi m_e c}\,\Theta_e^{2},
\qquad X \equiv \frac{\nu}{\nu_s},
\end{equation}
where $B$ is the magnetic field strength, $\theta_B$ is the pitch angle between the electron velocity and the magnetic field, $m_e$ is the electron mass, and $\Theta_e = k_B T_e/(m_e c^2)$ is the dimensionless electron temperature, with $T_e$ denoting the electron temperature and $k_B$ the Boltzmann constant. From that, we define the emissivities as
\begin{gather}
j_{\nu, I} = \frac{n_e e^{2} \nu}{2\sqrt{3}\, c\, \Theta_e^{2}}\, \mathcal{I}_I(X), \\
j_{\nu,Q} = \frac{n_e e^{2} \nu}{2\sqrt{3}\, c\, \Theta_e^{2}}\, \mathcal{I}_Q(X), \\
j_{\nu, V} = \frac{2\, n_e e^{2} \nu \cot\theta_B}{3\sqrt{3}\, c\, \Theta_e^{3}}\, \mathcal{I}_V(X),
\end{gather}
where $\mathcal{I}$ is the approximation of the fitted polynomials
\begin{gather}
\begin{aligned}
\mathcal{I}_I(X) &= 2.5651\left(1 + 1.92\,X^{-1/3}
+ 0.9977\,X^{-2/3}\right)\\
&\quad\times \exp\!\left(-1.8899\,X^{1/3}\right),\\
\mathcal{I}_Q(X) &= 2.5651\left(1 + 0.93193\,X^{-1/3}
+ 0.499873\,X^{-2/3}\right)\\
&\quad\times \exp\!\left(-1.8899\,X^{1/3}\right),\\
\mathcal{I}_V(X) &= \left(\frac{1.81384}{X}
+ \frac{3.42319}{X^{2/3}}\right.\left. + \frac{0.0292545}{X^{1/2}}
+ \frac{2.03773}{X^{1/3}}\right)\\
&\quad\times \exp\!\left(-1.8899\,X^{1/3}\right).
\end{aligned}
\end{gather}
The sign of $j_{\nu, Q}$ depends on the convention used for the polarization basis. In the convention adopted by \texttt{symphony} \citep{Pandya_2016}, $j_{\nu,Q}$ is negative for the usual synchrotron polarization orientation. Since the transfer scheme below assumes a fractional polarization of the emissivity strictly below unity, $(j_{\nu,Q}^2 + j_{\nu,U}^2 + j_{\nu,V}^2)^{1/2}$ is capped at $0.99\, j_{\nu,I}$. Along field lines ($\sin\theta_B = 0$) there is no synchrotron emission or absorption, and only Faraday rotation is kept.

For the unpolarized images, we instead use the Stokes $I$ fit of Ref.~\cite{Leung_2011},
\begin{gather}
j_\nu = \frac{\sqrt{2}\,\pi e^2 n_e \nu_s}{3\,c\,K_2(1/\Theta_e)}
\left(X^{1/2} + 2^{11/12} X^{1/6}\right)^2 \exp\!\left(-X^{1/3}\right),
\\
\nu_s = \frac{2}{9}\,\frac{eB}{2\pi m_e c}\,\Theta_e^2 \sin\theta_B ,
\end{gather}
with $X = \nu/\nu_s$ and absorption from Kirchhoff's law, $\alpha_\nu = j_\nu / B_\nu(T_e)$.

\subsection{Absorptivities}

For a thermal distribution, the absorptivities follow from Kirchhoff's law,
\begin{gather}
\alpha_{\nu, S} = \frac{j_{\nu, S}}{B_\nu(T_e)}, \\
B_\nu(T_e) = \frac{2 h \nu^{3}}{c^{2}}
  \left[\exp\!\left(\frac{h\nu}{k_B T_e}\right) - 1\right]^{-1},
\end{gather}
where $S \in \{I, Q, U, V\}$, which guarantees $\alpha_I > (\alpha_Q^2 + \alpha_U^2 + \alpha_V^2)^{1/2}$
given the cap on the emissivity above.

\subsection{Rotativities}

We expect the effects of Faraday rotation and Faraday conversion to manifest as radiation travels through a magnetized plasma. These are encoded in $\rho_{\nu, V}$ and $\rho_{\nu, Q}$, respectively. We use the fits of Refs.~\cite{Shcherbakov_2008} and \cite{Dexter_2016}, which interpolate between the cold and the ultrarelativistic limits. With the plasma frequency $\omega_p^{2} = 4\pi n_e e^{2}/m_e$, where $e$ is the electron charge and $n_e$ is the electron number density, the cyclotron frequency $\omega_0 = e B/(m_e c)$, and
\begin{equation}
X_F = \Theta_e \left[\sqrt{2}\,\sin\theta_B
  \left(\frac{10^{3}\, \omega_0}{2\pi\nu}\right)\right]^{1/2},
\end{equation}
we can write the rotation and conversion components as
\begin{align}
\rho_{\nu, Q} &= \frac{\omega_p^{2}\, \omega_0^{2} \sin^{2}\theta_B}{2\, c\, (2\pi\nu)^{3}}
  \left[\frac{K_1(\Theta_e^{-1})}{K_2(\Theta_e^{-1})} + 6\,\Theta_e\right] f(X_F), \\
\rho_{\nu, V} &= \frac{\omega_p^{2}\, \omega_0 \cos\theta_B}{c\, (2\pi\nu)^{2}}\,
  \frac{K_0(\Theta_e^{-1})}{K_2(\Theta_e^{-1})}\, g(X_F),
\end{align}
where $K_n$ are modified Bessel functions of the second kind of order $n$ and

\begin{align}
f(X) &= 2.011\,e^{-X^{1.035}/4.7}
- \cos\!\left(\frac{X}{2}\right)e^{-X^{1.2}/2.73}
\nonumber\\
&\quad - 0.011\,e^{-X/47.2}
\nonumber\\
&\quad + \left[0.011\,e^{-X/47.2}
- \frac{2^{-1/3}\pi\times10^4}{3^{23/6}}X^{-8/3}\right]
\nonumber\\
&\qquad\times\frac{1}{2}\left[
1+\tanh\!\left(\frac{\ln X-\ln120}{0.1}\right)
\right],\\
g(X) &= 1-0.11\ln(1+0.035\,X).
\end{align}
The function $f$ is the modified factor of Ref.~\cite{Dexter_2016} (their eq.~B13), which reproduces the large-$X$ asymptote of $\rho_Q$. $g$ is the correction of Ref.~\cite{Shcherbakov_2008} to the ratio $K_0/K_2$, which remains accurate down to low temperatures. In the limit $\Theta_e \to 0$ (where $K_2$ underflows) the Bessel-function ratios are set to unity, recovering the cold-plasma expressions.

\subsection{Brisk Light for GRMHD Snapshots}
\label{sec:brisklight}

As the light propagates through the spacetime, the accretion flow moves, changing the plasma configuration and therefore the emissivity, absorption and rotativities. Furthermore, different light rays that reach the camera at the same time were emitted at different times. Fast light, the common and computationally cheaper approach, assumes that light travels much faster than the plasma evolves, so that the flow is treated as static while the light propagates. This assumption breaks down, especially in regions where particles are accelerated to relativistic speeds, such as winds or jets \citep{Tsunetoe_2026}. 

A more complete scheme, namely slow light, achieves a correct description by loading different GRMHD snapshots and therefore allows emission and absorption to be time-dependent. This approach, however, can be storage expensive, requiring a high cadence \citep{Wong_2024}.

In this work, we study the brisk-light prescription \citep{Rojas_Paternina_2026}, which represents an intermediate approach between the two schemes. Instead of loading every snapshot that the rays sample, it loads only the snapshots around the dominant emission times of each lensing band, which it identifies from the distribution of crossing times of that band. In our implementation, a brisk-light frame then costs about as much as a fast-light frame, while the memory grows with the width of the windows (Section~\ref{sec:benchmark}). Brisk light uses exactly the same geodesics, redshift factors and radiative transfer as slow light, and modifies only the underlying GRMHD snapshots at which the plasma is described.
 
Since the geodesics are traced backwards from the camera, each crossing of the equatorial plane at $r < 100\,r_g$ is assigned to the lensing band $n$ given by its order counted from the camera\footnote{For the geometrical properties of the spacetime, camera location and resolution, the number of midplane crossings criterion yields the same result as the number of turning points of $z = r\cos(\theta)$.}, so that the crossing closest to the camera along the ray, $n=0$, corresponds to the direct image. Crossings with a band above the highest one that is tracked, $n_{\max} = 2$, are grouped into $n_{\max}$ instead of being discarded. At our resolution, no ray reaches beyond $n = 4$ and rays with $n>2$ are sufficiently rare that they do not significantly affect the results

For each band, we collect the time that each pixel's ray crosses the equatorial plane at $r < 100\,r_g$, one sample per crossing. We estimate the distribution of these crossing times, trimmed to its $0.25$--$99.75\%$ quantiles, preventing a small number of outliers from artificially broadening the distribution and affecting the bandwidth, with a Gaussian kernel density estimate (KDE), and take its mode as the reference time $\bar t_n$ of the band. The kernel width follows Silverman's rule \citep{silverman_2018},
\begin{equation}
    h = 0.9N_n^{-1/5} \min \left(\sigma_n, \frac{\mathrm{IQR}_n}{1.349}\right),
\end{equation}
where $\sigma_n$ is the standard deviation, $\mathrm{IQR}_n$ is the interquartile range and $N_n$ is the number of crossing times of band $n$. As more crossing times are collected, more information is available about the distribution, so narrower Gaussians can be used.

The reference time ($\bar t_0$) used to characterize the $n = 0$ emission is instead fixed so that brisk and fast light share a single clock. We fix it to the peak of the emission-weighted distribution of the direct image's emission times, computed once per inclination from a single reference snapshot ($t = 10499\,r_g/c$), and used unchanged in every brisk- and fast-light run. For this we take every radiating integration step $s$ of the rays, assign it to the band of the equatorial crossing nearest to it along the ray, and weight it by
\begin{equation}
  w_s = \frac{j_\nu}{\nu^2}\, d\lambda_s ,
  \label{eq:weight}
\end{equation}
the invariant emissivity times the affine step, with $\nu$ the fluid-frame frequency of a photon observed at $230\,\mathrm{GHz}$. The mode of the KDE of the weighted times of the direct image gives $\bar t_0 = -1024.6\,r_g/c$ at $\theta_o = 30^\circ$ and $-1025.9\,r_g/c$ at $\theta_o = 80^\circ$. These times are negative because we set $t = 0$ when the light reaches the camera, at $r_o = 1000\,r_g$.
  
During the radiative integration step, we do not load every snapshot. Instead, each band keeps only the snapshots covering a time window $\mathcal{T}_{n,p}$, defined as the shortest interval that contains the band's reference time and at least a fraction $p \in [0,1]$ of its crossing times. The window need not be centered on the reference time. Unlike the original construction \citep{Rojas_Paternina_2026}, we do not clip the emission times to the window edges, the windows only select which snapshots are loaded. For every $p$, each integration step keeps its own time and reads the flow interpolated linearly between the two loaded snapshots that bracket it, and steps whose time falls outside the loaded snapshots see the flow at the nearest one. As $p \rightarrow 1$, the loaded snapshots cover every time the rays sample and brisk light becomes slow light, whereas as $p \rightarrow 0$, each window shrinks to its reference time. In the latter limit, each band loads only the two snapshots that bracket its reference time, six in total, and a step whose time falls between the reference times of two bands reads a linear interpolation of both. 

For comparison, in our implementation, slow light holds three consecutive snapshots in memory and evaluates each integration step at its own time, interpolating the flow linearly between the two snapshots that bracket it. In turn, fast light renders the frame at camera time $T_k$ from the single snapshot nearest to $t_k = T_k + \bar t_0$, without interpolation.

\subsection{Simulation Setup}
\label{sec:grmhd_setup}

In our comparisons, we run a GRMHD simulation using the GPU-accelerated code \texttt{KHARMA} \citep{Prather_2024}, a finite-volume, Godunov-based code designed to evolve relativistic accretion flows in curved spacetime. 

We initialize the simulation with a Fishbone-Moncrief equilibrium torus \citep{Fishbone_1976}, with an inner radius $r_{\rm in} = 20\,r_g$, a pressure maximum at $r_{\rm max} = 41\,r_g$ and a spin of $a^*= 0.9375$. The initial magnetic field is seeded with poloidal loops, with a vector potential prescription following Ref.~\cite{Wong_2022},
\begin{equation}
A_\phi = \max\left[
\frac{\rho}{\rho_{\max}}
\left(\frac{r}{r_0}\sin\theta\right)
e^{-r/400}-0.2, 0
\right],
\end{equation}
where $\rho_{\max}$ is the maximum density in the torus and $r_0$ is the inner radial boundary of the computational domain. The magnetic field is initialized from the curl of this vector potential and normalized to obtain the desired initial magnetic flux. This is done considering the ratio of gas and magnetic pressure $\beta = P_{\rm gas}/P_{\rm b} = 100$.

The resolution of our simulation is $256 \times 128 \times 128$ with transmitting polar boundary conditions. We run the simulation until $t = 10{,}000\, r_g/c$ to achieve an inflow equilibrium in the inner regions of the simulation and write the outputs with a cadence of $1\, r_g/c$, until reaching $t = 14{,}000 \, r_g/c$. The analysis performed in this paper corresponds to this period.

\subsection{Imaging Setup and Synchronization}

We set up the camera for two different inclination angles $\theta_o = 30^\circ$ and~ $\theta_o = 80^\circ$, as we expect the lensing effects to be stronger near an edge-on view. The parameters used to compute the image are described in Table~\ref{tab:parameters}.

\begin{table}
\centering
\caption{Parameters used to compute the images. The mass $M_{\rm BH}$ and distance $D$ are those adopted for Sgr~A*. $R_{\rm high}$ and $R_{\rm low}$ set the electron temperature through Eq.~\eqref{eq:r_model}. The mean flux is the target of the time-averaged compact flux, Eq.~\eqref{eq:flux}, to which $M_{\rm unit}$ is fitted separately for each inclination.}
\label{tab:parameters}
\begin{tabular}{ll}
\hline
Parameter & Value \\
\hline
Black hole mass $M$ & $4.14 \times 10^{6}\,M_\odot$ \\
Distance $D$ & $8.127\,{\rm kpc}$ \\
Inclination $\theta_o$ & $30^\circ$, $80^\circ$ \\
Frequency $\nu$ & $230\,{\rm GHz}$ \\
$R_{\rm high}$, $R_{\rm low}$ & $160$, $1$ \\
Field of view & $200\,\mu{\rm as}$ \\
Resolution & $420 \times 420$ \\
Mean flux & $2.4\,{\rm Jy}$ \\
\hline
\end{tabular}
\end{table}

In this table, $R_{\rm high}$ and $R_{\rm low}$ are post-processing parameters to estimate the electron temperature in different regions of the disk, since the GRMHD simulation evolves a single fluid temperature. We use the model described in Ref.~\cite{Moscibrodzka_2016}, which follows
\begin{equation}
R = \frac{T_p}{T_e} = R_{\rm high} \frac{(\beta/\beta_{\rm crit})^2}{1 + (\beta/\beta_{\rm crit})^2} + R_{\rm low} \frac{1}{1 + (\beta/\beta_{\rm crit})^2},
\label{eq:r_model}
\end{equation}
where $\beta_{\rm crit} = 1$.

GRMHD simulations are scale-free, meaning that, in the low-accretion-rate, non-radiative regime, the torus dynamics are independent of the physical density normalization. However, the physical units become important when radiative processes are included, as the emissivity and opacity depend on the physical density of the plasma. This normalization is controlled by the parameter $M_{\rm unit}$, which specifies the physical mass of the disk, in grams, corresponding to one code mass unit. We follow the EHT procedure \citep{EHTC_VI_M87, EHTSgrAPaper5} of fitting $M_{\rm unit}$ to an average compact flux
\begin{gather}
    F_\nu = \sum_{i=1}^{N_x}\sum_{j=1}^{N_y} I_\nu(i,j)\,\Delta\Omega ,
    \label{eq:flux}
    \\
    \Delta\Omega = \frac{\Delta x\,\Delta y}{D^2}
    = \left(\frac{\mathrm{FOV}_x}{N_x}\right)\left(\frac{\mathrm{FOV}_y}{N_y}\right).
\end{gather}
This fitting process uses $100$ snapshots evenly spaced over $t = 10000$--$11000\,r_g/c$, where we compute a small $80\times80$ image, calculate the compact flux for each of the 100 images, calculate the time average $F_{\nu}$ and update $M_{\rm unit}$ iteratively until within $1\%$ of the target value of $F_{\nu} = 2.4 \, \rm{Jy}$. The fitting found $M_{\rm unit} =  2.438 \times 10^{17}\, \rm{g}$ for $\theta_o = 30^\circ$ and $M_{\rm unit} = 2.778 \times 10^{17}\, \rm{g}$ for $\theta_o = 80^\circ$.

Synchronizing fast- and brisk-light images with slow light requires accounting for the time photons spend traveling from the emitting plasma to the camera. In slow light, a photon received by the camera at a certain time may have been emitted from different fluid snapshots along its trajectory. The time of the first slow-light image is therefore $t_{\rm init} = t_{\rm snapshot} + t_{\rm longest \,geodesic}$, where $t_{\rm snapshot}$ is the time of the initial GRMHD snapshot and $t_{\rm longest\, geodesic}$ is the travel time along the longest ray. However, using this initial snapshot to synchronize fast light would not ensure a meaningful comparison because most of the observed emission originates from the plasma at a later time than the initial snapshot.

We use the reference time of the direct image defined in Section~\ref{sec:brisklight}, $\bar t_0 = -1024.6\,r_g/c$ at $\theta_o = 30^\circ$ and $-1025.9\,r_g/c$ at $\theta_o = 80^\circ$. Fast light then renders the frame at camera time $T_k$ from the snapshot at $t_k = T_k + \bar t_0$, so that each fast-light frame shows the flow at the moment that dominates the corresponding slow-light frame. Brisk light uses the same reference, such that its $n = 0$ band is placed around $t_k$, and each band $n \geq 1$ around $t_k + (\bar t_n - \bar t_0)$, with $\bar t_n$ the mode of its crossing-time distribution, so that light that circles the black hole samples the flow at correspondingly earlier times. Frame $k$ of every prescription thus corresponds to the same camera time and can be compared directly with frame $k$ of slow light.

\begin{figure}
    \centering
    \includegraphics[width=\linewidth]{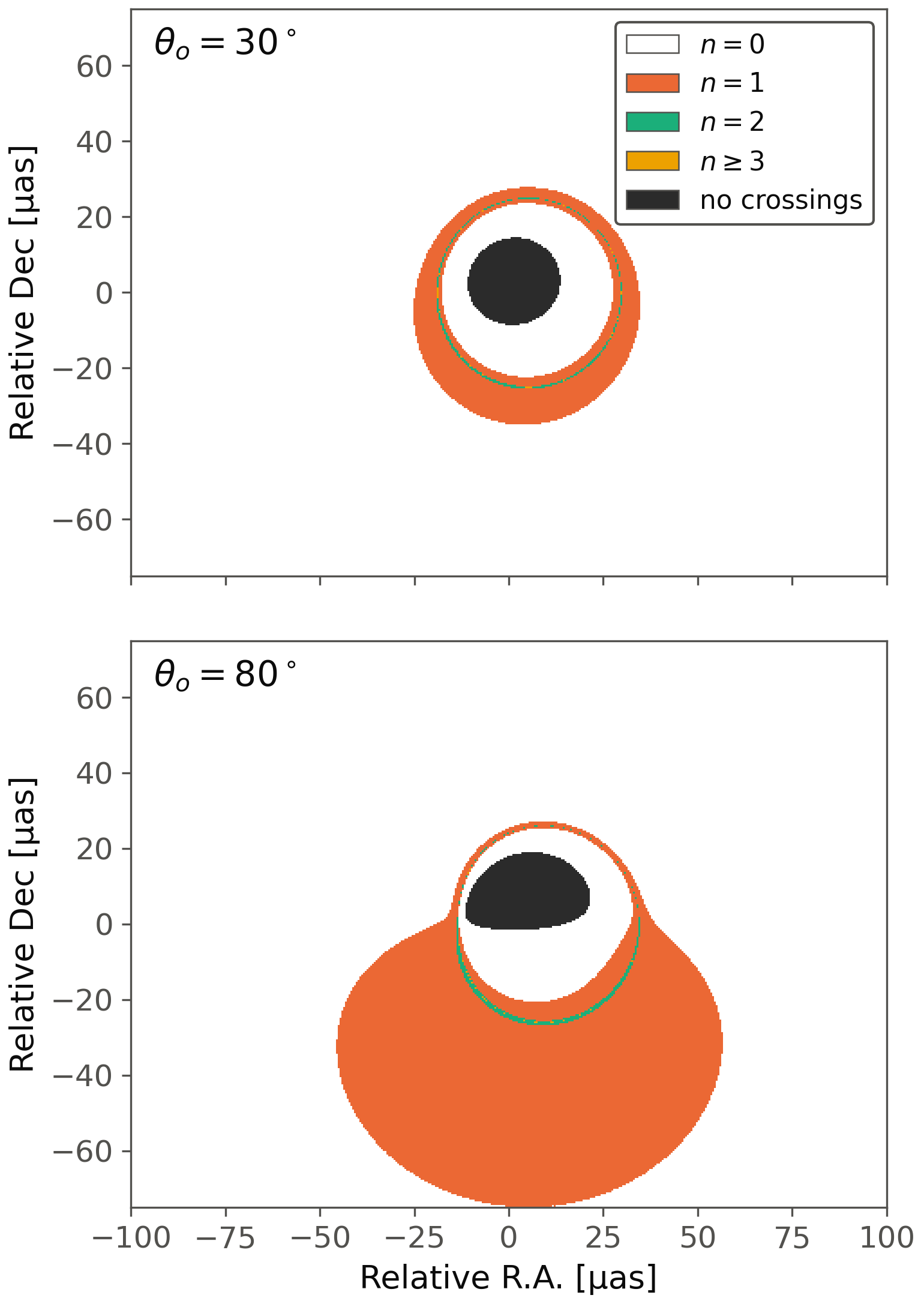}
     \caption{Highest lensing order reached by the geodesic of each pixel, for $\theta_o = 30^\circ$ (top) and $80^\circ$ (bottom). Pixels in black do not cross the equatorial plane inside $r < 100\,r_g$.}
  \label{fig:lensing_bands_pixels}
\end{figure}

\begin{figure}
      \centering
      \includegraphics[width=\linewidth]{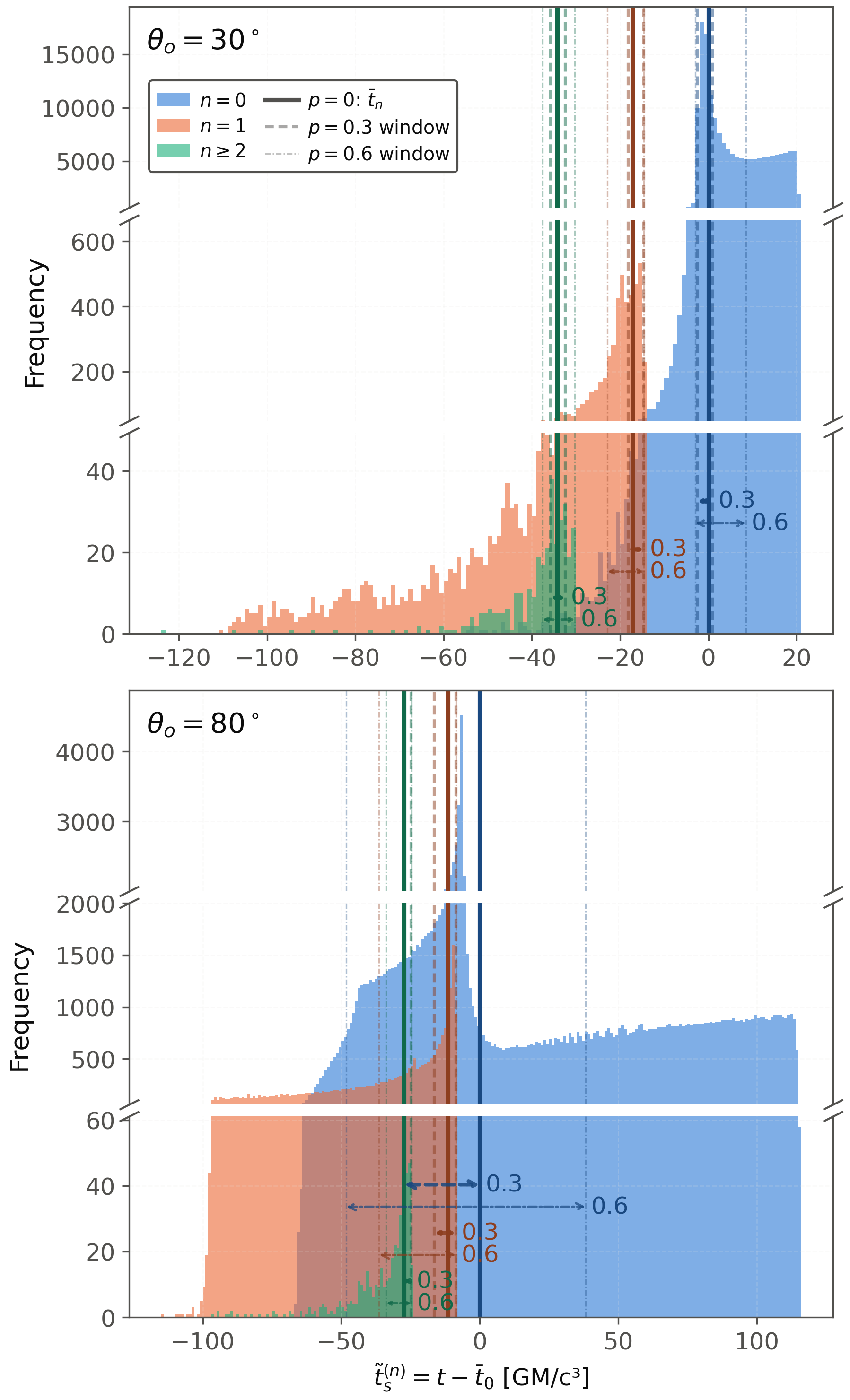}
      \caption{Distribution of the source times $\tilde t_s^{(n)} = t - \bar t_0$ at which the geodesics cross the equatorial plane inside $r < 100\,r_g$, for $\theta_o = 30^\circ$ (top) and $80^\circ$ (bottom), separated by lensing order $n$. Times are measured relative to the reference delay $\bar t_0$ used to synchronize fast and brisk light with slow light, and the vertical scale is broken to show both the large direct-image population and the much smaller higher-order ones. The solid lines mark each band's reference time $\bar t_n$, while the dashed and dotted-dashed lines represent the intervals for $p = 0.3$ and $p = 0.6$, respectively.}
      \label{fig:crossing_times}
  \end{figure}
  
In the code, the geodesic is computed once, since the spacetime is static and the camera position does not change. From there, we define the lensing band based on how many times each pixel crossed the equatorial plane. Figure~\ref{fig:lensing_bands_pixels} shows the highest lensing order reached by each pixel, and Figure~\ref{fig:crossing_times} the distribution of crossing times of each band, with its reference time $\bar t_n$, at both inclinations. The peak of the direct-image histogram sits a few $r_g/c$ from zero because the histogram counts crossings, while $\bar t_0$ is defined by the emission weighting of Eq.~\eqref{eq:weight}. At $\theta_o = 30^\circ$ the lensing orders occupy well separated time windows. At $\theta_o = 80^\circ$ the $n = 1$ image covers almost $15\%$ of the field of view and overlaps in time with the direct image, which alone spans more than $100\,r_g/c$ of source time. Sampling the whole image at one time, as fast light does, or loading only the snapshots that bracket each band's reference time, as brisk light with $p = 0$ does, is therefore a much poorer approximation for nearly edge-on viewing angles.

\section{Frame-by-Frame Comparison with Slow Light}
\label{sec:comparison}

Let us now compare fast light and brisk light with $p = 0$, $0.3$ and $0.6$ against slow light for the MAD simulation of Section~\ref{sec:grmhd_setup}. MAD flows are more turbulent, and hence more variable than standard and normal evolution (SANE) flows, so we expect brisk light to approximate slow light at least as well in SANE simulations.

\subsection{Light Curves}

We first compute the light curve $F_\nu(t_k)$ of each prescription at both inclinations, with $F_\nu$ given by Eq.~\eqref{eq:flux}. Since all prescriptions produce frame $k$ at the same camera time, we measure the accuracy of each approximation through its relative error with respect to slow light,
\begin{equation}
\mathrm{Rel. Error} = \frac{\left|F_\nu(t_k) - F_{\nu,\rm slow}(t_k)\right|}{F_{\nu,\rm slow}(t_k)}.
\label{eq:relerr}
\end{equation}

\begin{figure*}
      \centering
      \includegraphics[width=\linewidth]{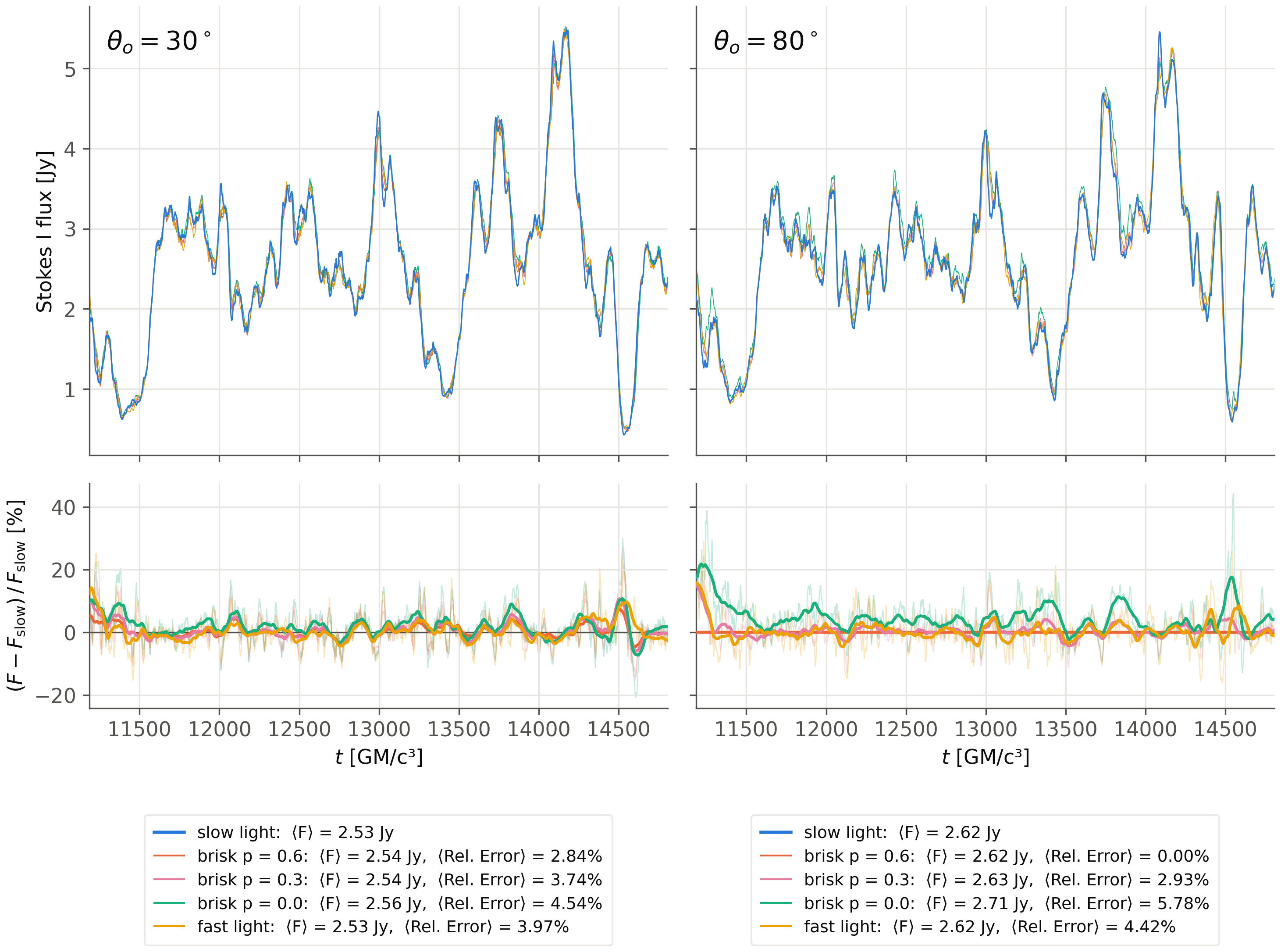}
      \caption{Light curves for an inclination of $\theta_o = 30^\circ$ (left) and $\theta_o = 80^\circ$ (right), over $4000\,r_g/c$ with one frame every $1\,r_g/c$, resulting in a total of $3624$ frames. Top: total Stokes $I$ flux for slow light (reference), brisk light with $p = 0.6$, $0.3$ and $0.0$, and fast light. Bottom: signed relative difference of each approximation from slow light, $(F - F_{\rm slow})/F_{\rm slow}$, per frame (transparent lines) and its running mean over $100\,r_g/c$ (solid lines, Eq.~\eqref{eq:run_mean_relerror}). The legend lists, for each run, the mean flux $\langle F \rangle$ and the mean relative error of Eq.~\eqref{eq:relerr}.}
      \label{fig:lightcurves}
\end{figure*}

We plot the light curves and their respective mean relative errors and fluxes in Figure~\ref{fig:lightcurves}. The solid lines in the lower panels of Figure~\ref{fig:lightcurves} are running means of the signed relative difference $\Delta_k = [F_\nu(t_k) - F_{\nu,\rm slow}(t_k)]/F_{\nu,\rm slow}(t_k)$ over a window of $100\,r_g/c$,
\begin{equation}
\overline{\Delta}_k = \frac{1}{N_k} \sum_{j = k - 50}^{k + 50} \Delta_j ,
\label{eq:run_mean_relerror}
\end{equation}
where $N_k$ is the number of frames in the window.

With the synchronization through $\bar t_0$ (Section~\ref{sec:brisklight}), the fast-light light curve already follows slow light closely, with mean relative errors of $3.97\%$ at $\theta_o = 30^\circ$ and $4.42\%$ at $80^\circ$ (Figure~\ref{fig:lightcurves}).

In our implementation, the accuracy of brisk light improves monotonically with $p$ at both inclinations. For $p=0$, brisk light performs worse than fast light, with mean relative errors of $4.54\%$ and $5.78\%$ for $\theta_o=30^\circ$ and $80^\circ$, respectively, corresponding to increases of approximately $15\%$ and $30\%$ relative to fast light.  We attribute this offset to the way a $p = 0$ frame is computed. Each band loads only the two snapshots that bracket its reference time, so an integration step whose time falls between the reference times of two bands, which are $10$--$20\,r_g/c$ apart, reads a linear interpolation between snapshots that far apart. Where such steps lie inside the emitting plasma, the gas that emits and the gas that absorbs in front of it are no longer sampled at consistent times. In the simulation, bright regions are also dense and partly absorb their own emission. Decorrelating emitter and absorber removes part of this self-absorption on average, and so raises the flux. Fast light neglects the light-travel time altogether, but it evaluates every ray in a single snapshot, which keeps this local correlation.

As $p$ increases, the time windows associated with each lensing band widen, allowing for a smoother temporal transition between bands and reducing the mismatch between the emission and absorption regions. This is reflected in the improved agreement with slow light. For $p=0.3$, the mean relative errors decrease to $3.74\%$ and $2.93\%$ at $\theta_o=30^\circ$ and $80^\circ$, respectively, already outperforming fast light at both inclinations. Increasing to $p=0.6$ further reduces these errors to $2.84\%$ and below $0.01\%$, respectively. In particular, at $\theta_o=80^\circ$, the agreement with slow light becomes remarkably close. We discuss this effect in more details in Section~\ref{sec:total_intensity_images}.

\subsection{Total-Intensity Images}
\label{sec:total_intensity_images}
\begin{figure*}
  \centering
  \includegraphics[width=\linewidth]{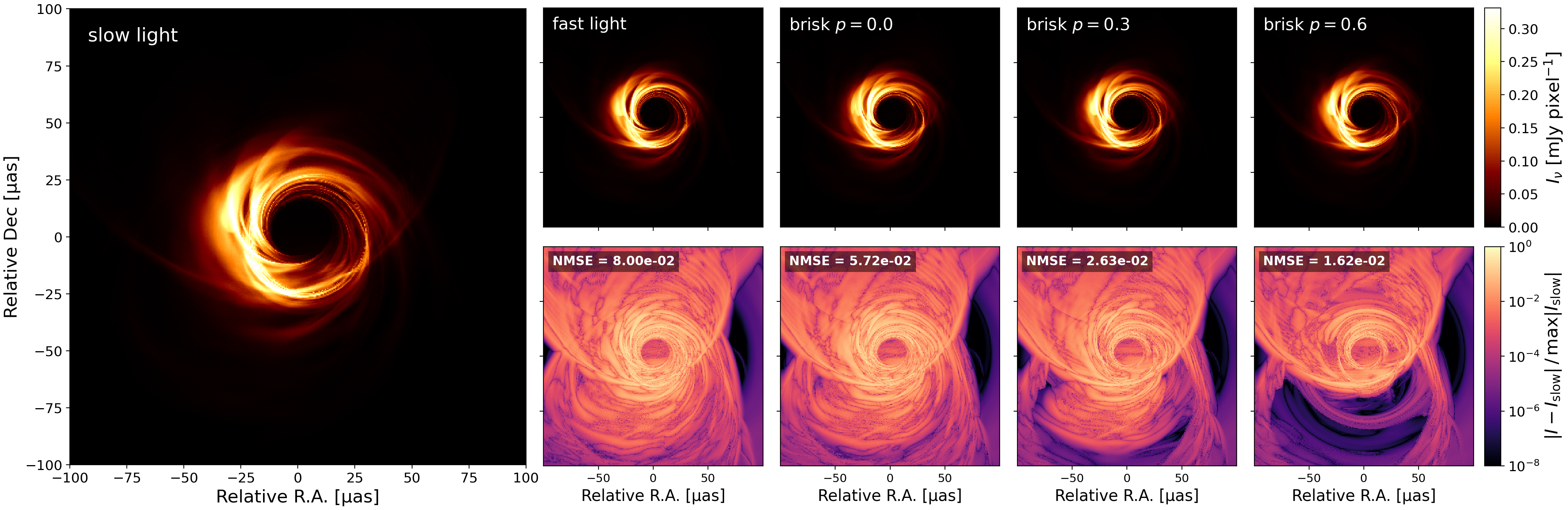}
  \caption{Stokes $I$ images for $\theta_o = 30^\circ$ at camera time $t = 11684.1\,r_g/c$ (corresponding to frame $500$). Top row, from left to right: slow light, fast light, and brisk light with $p = 0$, $0.3$ and $0.6$. Bottom row: relative error $|I - I_{\rm slow}|/\max I_{\rm slow}$ of each approximation with respect to slow light, on a logarithmic scale, with its NMSE (Eq.~\eqref{eq:nmse}) in the top-left corner. The error decreases with $p$, and for $p = 0.6$ it is higher in the thin lensed rings near the photon ring.}
  \label{fig:frame500_th30}
\end{figure*}

\begin{figure*}
  \centering
  \includegraphics[width=\linewidth]{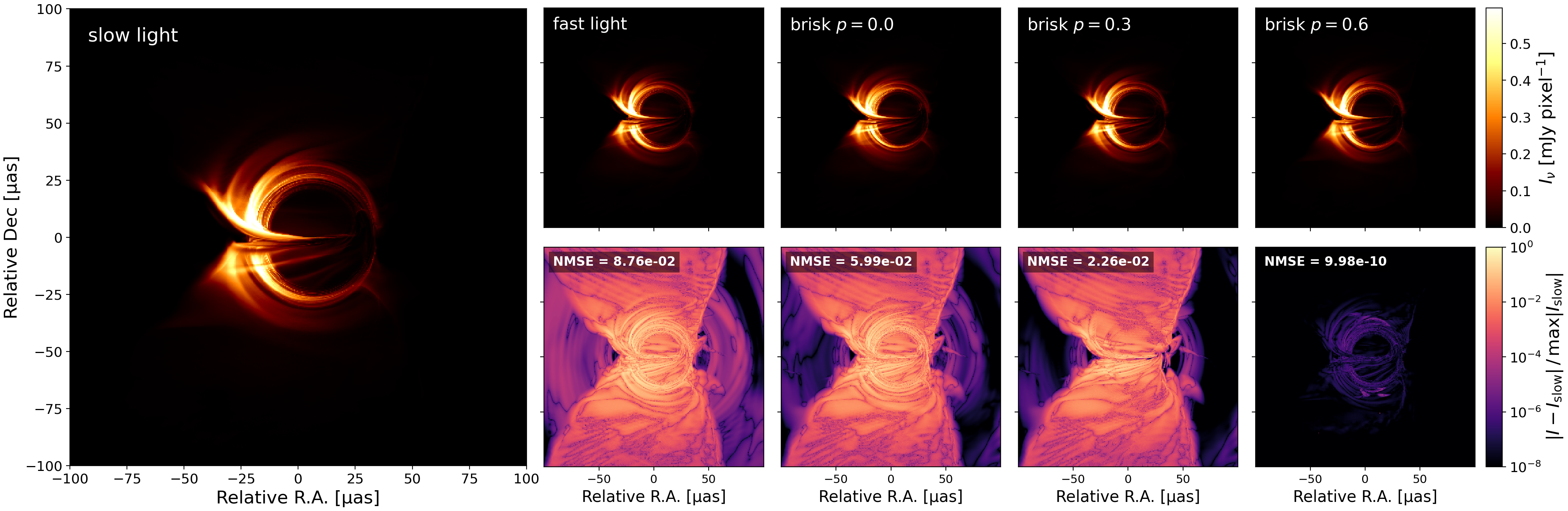}
  \caption{Same as Figure~\ref{fig:frame500_th30}, for $\theta_o = 80^\circ$ at camera time $t = 11683.9\,r_g/c$ (corresponding to frame $500$).}
  \label{fig:frame500_th80}
\end{figure*}

We compare the images pixel by pixel through the normalized mean square error (NMSE) with respect to slow light,
\begin{equation}
    \mathrm{NMSE}(t) = \frac{\sum_{i,j}\left[I_{\rm mode}(i,j,t) - I_{\rm slow}(i,j,t)\right]^2}{\sum_{i,j} I_{\rm slow}(i,j,t)^2},
    \label{eq:nmse}
\end{equation}
where the sum runs over all the pixels $i, j$. Figures~\ref{fig:frame500_th30} and~\ref{fig:frame500_th80} show frame 500 at both inclinations, together with the relative error of each approximation per pixel. The error decreases as $p$ increases, and already at $p = 0$ the NMSE of the frame is lower than that of fast light.

\begin{figure}
    \centering
    \includegraphics[width=\linewidth]{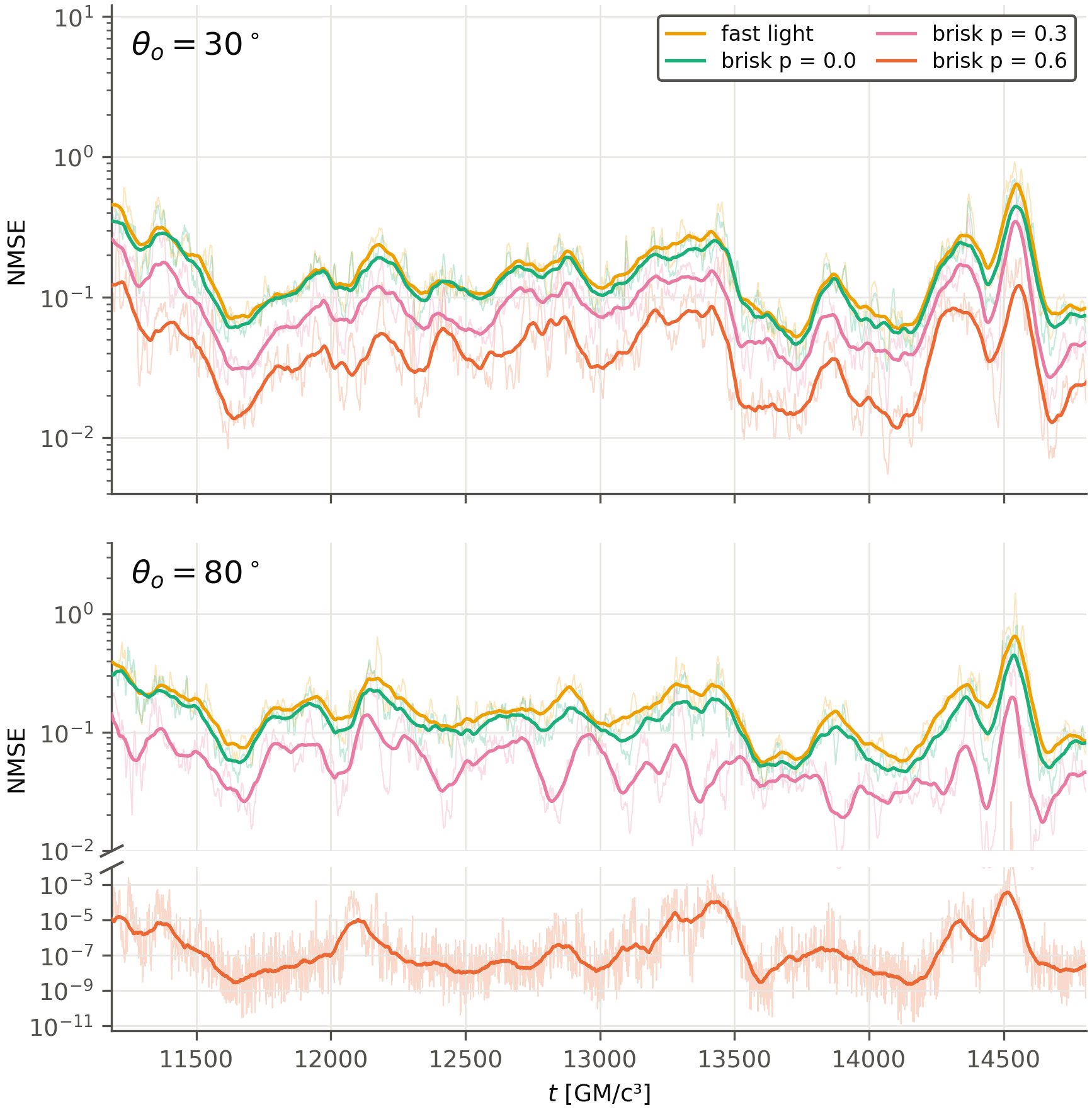}
    \caption{NMSE of the unpolarized Stokes $I$ images with respect to slow light as a function of time, for $\theta_o = 30^\circ$ (top) and $80^\circ$ (bottom). The vertical axis of the bottom panel is broken to show brisk light with $p = 0.6$. The transparent lines represent the per-frame NMSE, while the overlaying solid lines are the running mean (Eq.~\eqref{eq:run_mean_nmse}) over a window of $100\,r_g/c$.}
    \label{fig:nmse_per_time}
\end{figure}

To quantify the temporal evolution of image differences, we plot the NMSE per frame for each mode and both observer inclinations in Figure~\ref{fig:nmse_per_time} using a running mean, following
\begin{equation}
    \overline{\rm NMSE}_k = \exp\!\left( \frac{1}{N_k} \sum_{j = k - 50}^{k + 50} \ln [{\rm (NMSE)}_j] \right)
    \label{eq:run_mean_nmse}
\end{equation}
to smooth the time behavior. As expected, $p = 0.6$ consistently yields the lowest NMSE, with arithmetic mean values of $0.048$ and $8.6\times10^{-5}$ for $\theta_o = 30^\circ$ and $80^\circ$, respectively (Table~\ref{tab:nmse_unpol}).

At $p = 0.6$, the NMSE is almost three orders of magnitude smaller at $\theta_o = 80^\circ$ than at $30^\circ$. Near edge-on, rays cross the midplane at very different distances along the line of sight, and grazing rays can cross it at large radii, so the crossing times spread over a much wider range (Figure~\ref{fig:crossing_times}). The same $p$ then requires a broader time window, being 89 snapshots at $80^\circ$, against 33 at $30^\circ$ (Table~\ref{tab:window_fraction}).

To quantify how much of the emission each value of $p$ samples exactly, we weight every radiating step $s$ of every ray by $w_s$ (Eq.~\ref{eq:weight}), evaluated, for each of $20$ frames spread evenly across the whole movie, on the snapshot nearest that frame's time, and averaged over the frames, and compute
\begin{equation}
    f = \frac{\sum_{s \in \mathcal{S}} w_s}{\sum_s w_s},
\end{equation}
where $\mathcal{S}$ is the set of steps whose time falls between two loaded snapshots that are adjacent in the simulation output, so that the step reads the same flow as in slow light. Table~\ref{tab:window_fraction} lists these fractions. For $p = 0.6$, the loaded snapshots sample $99.9\%$ of the emission-weighted steps exactly at $\theta_o = 80^\circ$, including all of the direct image, against $63.4\%$ at $30^\circ$. At a comparable memory budget, the two inclinations perform similarly, with $p = 0.6$ at $30^\circ$ (33 snapshots) and $p = 0.3$ at $80^\circ$ (29 snapshots) give mean NMSE of $0.048$ and $0.065$ (Table~\ref{tab:nmse_unpol}) and mean light-curve errors of $2.84\%$ and $2.93\%$.

\begin{table}
\centering
\caption{Image NMSE of the unpolarized Stokes $I$ images with respect to slow light for all the frames. We calculate arithmetic mean, variance, minimum and maximum.}
\label{tab:nmse_unpol}
\begin{tabular}{llcccc}
\hline
$\theta_o$ & Mode & Mean & Var & Min & Max \\
\hline
$30^\circ$ & Fast light      & 0.173 & $1.5\times10^{-2}$ & 0.036 & 0.922 \\
& Brisk $p = 0$ & 0.151 & $9.6\times10^{-3}$ & 0.030 & 0.700 \\
& Brisk $p = 0.3$ & 0.097 & $5.9\times10^{-3}$ & 0.015 & 0.586 \\
& Brisk $p = 0.6$ & 0.048 & $1.3\times10^{-3}$ & 0.006 & 0.261 \\
\hline
$80^\circ$ & Fast light      & 0.172 & $1.6\times10^{-2}$ & 0.036 & 1.496 \\
& Brisk $p = 0$ & 0.136 & $8.5\times10^{-3}$ & 0.030 & 0.805 \\
& Brisk $p = 0.3$ & 0.065 & $3.2\times10^{-3}$ & 0.007 & 0.536 \\
& Brisk $p = 0.6$ & $8.6\times10^{-5}$ & $7.4\times10^{-7}$ & $1.3\times10^{-11}$ & 0.026 \\
\hline
\end{tabular}
\end{table} 

\begin{table*}
  \centering
  \caption{Fraction of the radiating integration steps, for each lensing band $n$ and for all bands, weighted by their emissivity, (top) $w_s$ (Eq.~\eqref{eq:weight}), or by their contribution to the Faraday depth, (bottom) $|\rho_{\nu,V}|ds$. Values are means over 20 frames spread evenly across the movie, with the weights of each frame computed from the snapshot nearest its time. \emph{\textquotedbl Covered exactly\textquotedbl} spans the steps whose time falls between two loaded snapshots that are adjacent in the simulation output, so that they read the same flow as in slow light. \emph{\textquotedbl In own window\textquotedbl}, in turn, considers steps whose time falls inside the window $\mathcal{T}_{n,p}$ of their own band. A step can be covered exactly by the snapshots of another band, which is why the first fraction can exceed the second.}
  \label{tab:window_fraction}
  \begin{tabular}{l l c cccc  cccc}
  \hline
  & & & \multicolumn{4}{c}{Covered exactly [\%]} & \multicolumn{4}{c}{In own window [\%]} \\
  $\theta_o$ & Mode & Snapshots & $n=0$ & $n=1$ & $n=2$ & All & $n=0$ & $n=1$ & $n=2$ & All \\
  \hline
  \multicolumn{11}{l}{Weighted by emission ($w_s$)} \\
  \hline
  $30^\circ$ & Brisk $p = 0$   & 6  & 6.5  & 15.6 & 12.8 & 7.9  & 0    & 0    & 0    & 0    \\
           & Brisk $p = 0.3$ & 17 & 34.7 & 56.3 & 56.4 & 38.0 & 23.2 & 51.8 & 39.2 & 27.5 \\
           & Brisk $p = 0.6$ & 33 & 59.3 & 87.1 & 78.3 & 63.4 & 54.4 & 84.3 & 71.0 & 58.8 \\
  \hline
  $80^\circ$ & Brisk $p = 0$   & 6  & 7.1  & 10.0 & 5.5  & 8.0  & 0    & 0    & 0    & 0    \\
           & Brisk $p = 0.3$ & 29 & 66.9 & 80.2 & 21.8 & 70.5 & 66.9 & 47.9 & 12.7 & 59.2 \\
           & Brisk $p = 0.6$ & 89 & 100  & 100  & 93.7 & 99.9 & 100  & 69.0 & 55.6 & 88.5 \\
  \hline
  \multicolumn{11}{l}{Weighted by Faraday rotation ($|\rho_{\nu,V}|ds$)} \\
  \hline
  $30^\circ$ & Brisk $p = 0$   & 6  & 3.5  & 6.5  & 6.3  & 3.6  & 0    & 0    & 0    & 0    \\
           & Brisk $p = 0.3$ & 17 & 15.8 & 25.3 & 30.1 & 16.1 & 9.9  & 17.0 & 20.8 & 10.1 \\
           & Brisk $p = 0.6$ & 33 & 40.0 & 55.0 & 44.8 & 40.4 & 35.2 & 40.5 & 40.0 & 35.3 \\
  \hline
  $80^\circ$ & Brisk $p = 0$   & 6  & 3.1  & 5.0  & 4.6  & 3.2  & 0    & 0    & 0    & 0    \\
           & Brisk $p = 0.3$ & 29 & 28.4 & 59.3 & 20.6 & 30.9 & 28.1 & 26.5 & 12.8 & 28.0 \\
           & Brisk $p = 0.6$ & 89 & 72.2 & 84.4 & 72.4 & 73.2 & 71.6 & 54.4 & 36.4 & 70.2 \\
  \hline
  \end{tabular}
  \end{table*}

Although fast light gives a closer total flux than brisk light with $p=0$, brisk light with $p=0$ has the lower mean NMSE at both inclinations (Table~\ref{tab:nmse_unpol}: $0.151$ and $0.136$, against $0.173$ and $0.172$), which suggests that it reproduces the spatial distribution of the emission better.

\begin{figure*}
  \centering
  \includegraphics[width=\linewidth]{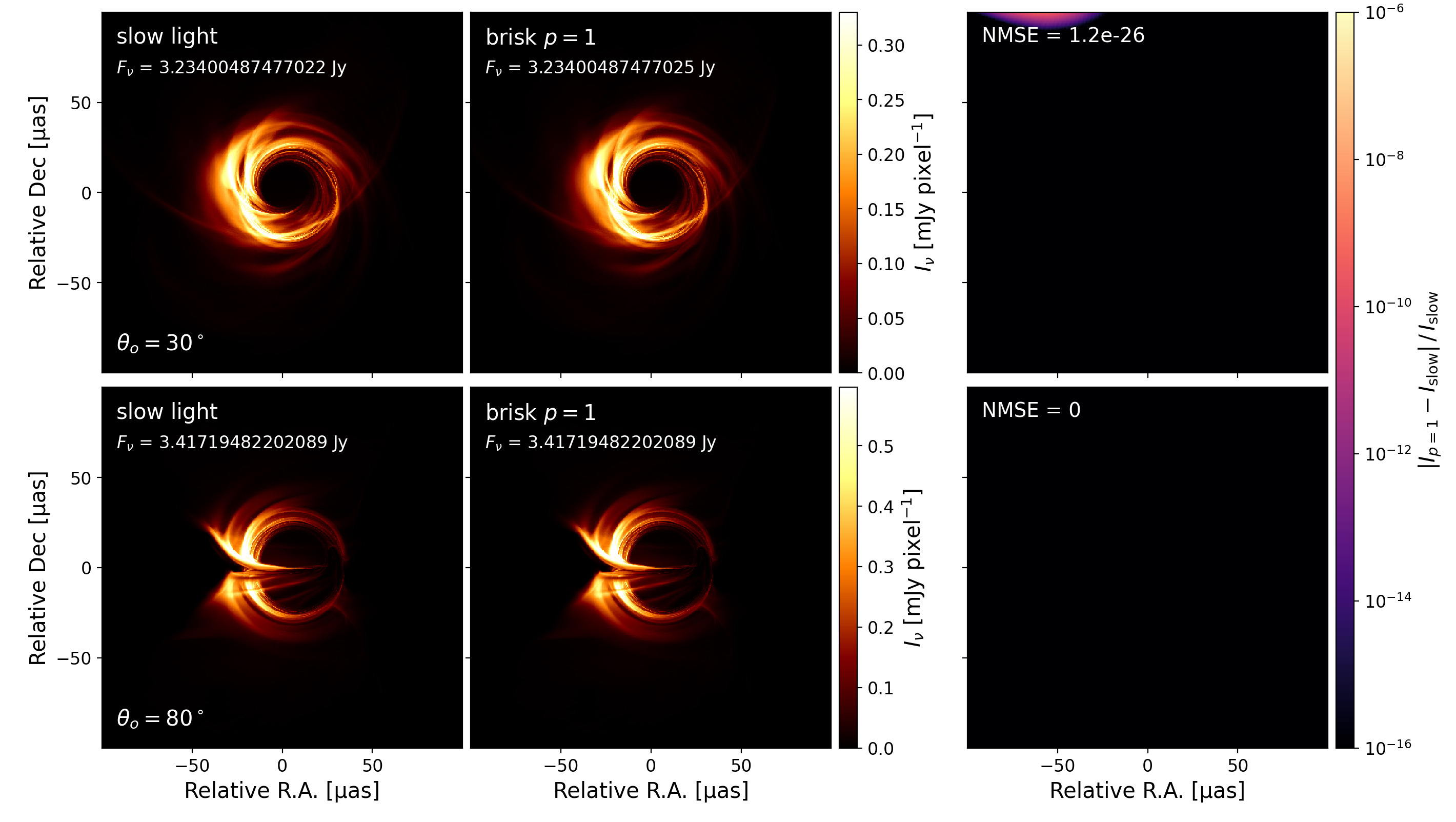}
  \caption{Slow-light and brisk-light ($p = 1$) images of frame 500, the frame of Figures~\ref{fig:frame500_th30} and~\ref{fig:frame500_th80}. Top row: $\theta_o = 30^\circ$. Bottom row: $\theta_o = 80^\circ$. Left: slow light. Middle: brisk light with $p = 1$. Right: relative difference per pixel, $|I_{p=1} - I_{\rm slow}|/I_{\rm slow}$, on a logarithmic scale, with the NMSE of Eq.~\eqref{eq:nmse}. The image panels list the compact flux $F_\nu$.}
  \label{fig:frames500_p1_comparison}
\end{figure*}

As a validation, we render frame 500 with $p = 1$, for which the window of every lensing band contains all of its emission times, so that brisk light should reduce to slow light. Figure~\ref{fig:frames500_p1_comparison} compares the two unpolarized images at both inclinations. At $\theta_o = 80^\circ$, the two images are identical in every pixel ($\rm{NMSE} = 0$) and have the same total flux. At $\theta_o = 30^\circ$, almost all of the pixels are identical, the total fluxes agree to 14 significant digits, and $\mathrm{NMSE} = 1.2\times10^{-26}$. The differences are confined to pixels along the upper edge of the field of view, where the rays cross faint emission at $r > 100\,r_g$ on their way in from the camera. Brisk light loads only the snapshots spanning the emission times within $r = 100\,r_g$, and reads the flow beyond this radius from the nearest loaded snapshot. At $\theta_o = 80^\circ$, no ray picks up a measurable contribution from $r > 100\,r_g$. Since the agreement follows from the construction, we show this check for a single frame.

\begin{table*}
\centering
\caption{Image NMSE of the linear polarization $P = Q + iU$ and of the circular polarization $V$ with respect to slow light, over the 3624 frames: mean, variance, minimum and maximum. The last column is the time mean of the rms difference in electric-vector position angle, weighted by $|P_{\rm slow}|^2$. Two images with the same $|P|$ and uncorrelated polarization angles have NMSE $= 2$ and an rms angle difference of $52^\circ$.}
\label{tab:nmse_pol}
\begin{tabular}{ll cccc cccc c}
\hline
& & \multicolumn{4}{c}{$P = Q + iU$} & \multicolumn{4}{c}{$V$} & \\
$\theta_o$ & Mode & Mean & Var & Min & Max & Mean & Var & Min & Max & $\langle\Delta\chi_{\rm rms}\rangle$ \\
\hline
$30^\circ$ & Fast light      & 1.174 & $8.4\times10^{-2}$ & 0.571 & 2.210 & 1.110 & $7.1\times10^{-2}$ & 0.426 & 2.351 & $36.0^\circ$ \\
& Brisk $p = 0$ & 1.141 & $8.3\times10^{-2}$ & 0.575 & 2.091 & 0.961 & $6.2\times10^{-2}$ & 0.315 & 2.198 & $35.3^\circ$ \\
& Brisk $p = 0.3$ & 0.943 & $8.0\times10^{-2}$ & 0.404 & 1.989 & 0.512 & $3.6\times10^{-2}$ & 0.105 & 1.477 & $32.2^\circ$ \\
& Brisk $p = 0.6$ & 0.599 & $8.0\times10^{-2}$ & 0.167 & 1.953 & 0.184 & $1.8\times10^{-2}$ & 0.032 & 1.447 & $24.4^\circ$ \\
\hline
$80^\circ$ & Fast light      & 1.987 & $2.3\times10^{-2}$ & 1.364 & 2.652 & 1.046 & $1.4\times10^{-1}$ & 0.325 & 2.979 & $51.6^\circ$ \\
& Brisk $p = 0$ & 2.030 & $2.7\times10^{-2}$ & 1.373 & 2.806 & 0.921 & $1.1\times10^{-1}$ & 0.316 & 2.154 & $51.5^\circ$ \\
& Brisk $p = 0.3$ & 1.978 & $2.0\times10^{-2}$ & 1.202 & 2.665 & 0.612 & $8.3\times10^{-2}$ & 0.103 & 1.875 & $51.5^\circ$ \\
& Brisk $p = 0.6$ & 0.294 & $1.2\times10^{-1}$ & 0.017 & 2.210 & $2.0\times10^{-4}$ & $2.6\times10^{-6}$ & $1.2\times10^{-8}$ & 0.042 & $14.5^\circ$ \\
\hline
\end{tabular}
\end{table*}

\subsection{Polarization and Faraday Rotation}

\begin{figure*}
    \centering
    \includegraphics[width=\linewidth]{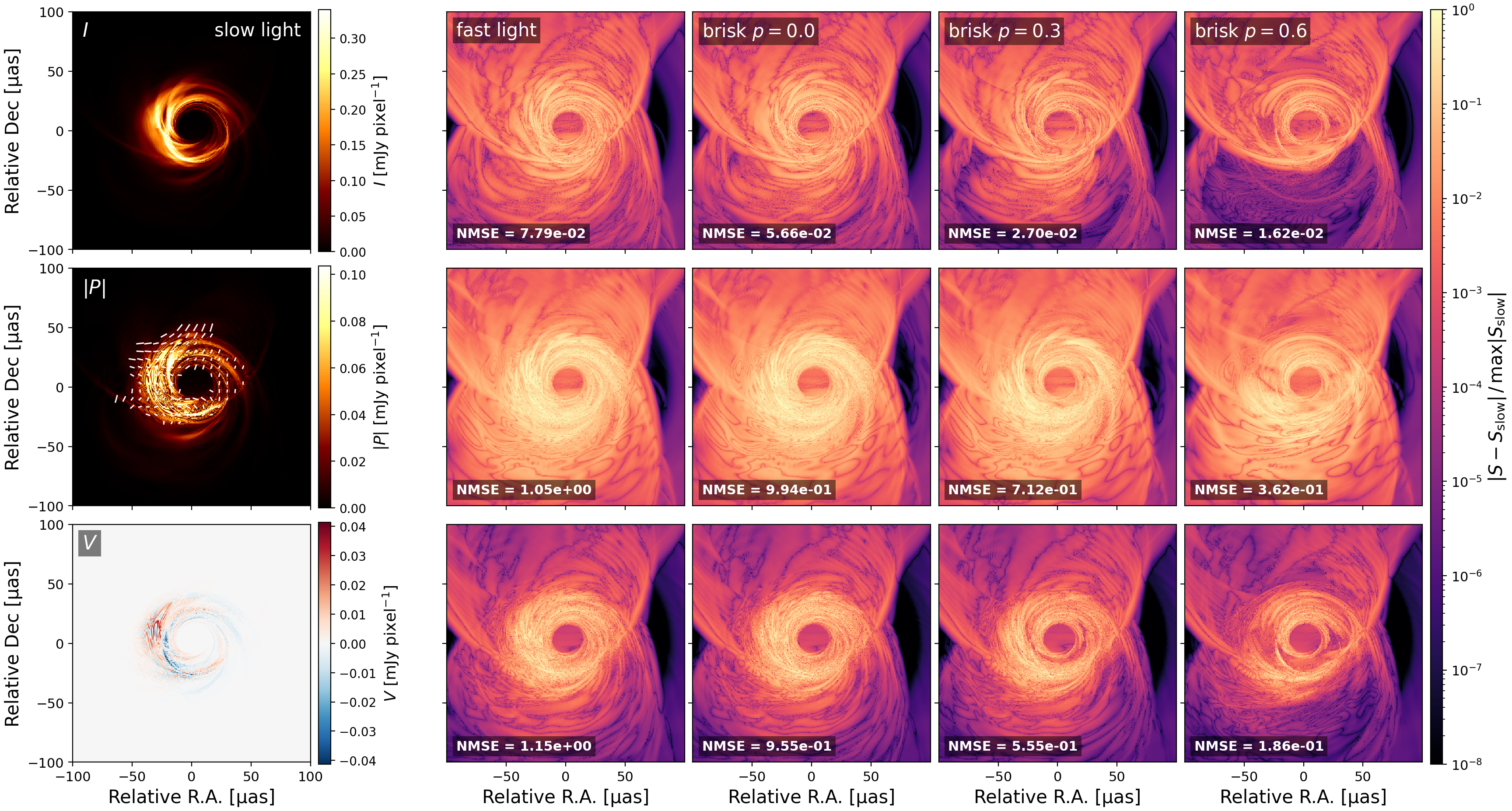}
    \caption{Frame 500 of the polarized runs at $\theta_o = 30^\circ$ ($t = 11684.1\,r_g/c$). Top row: Stokes $I$, computed with the emissivities of Ref.~\citep{Dexter_2016}. Middle row: linear polarization $P = Q + iU$, shown for slow light as $|P|$ with ticks along the EVPA. Bottom row: circular polarization $V$. Left column: slow light. Other columns: residual $|S - S_{\rm slow}|/\max|S_{\rm slow}|$ of fast light and of brisk light with $p = 0$, $0.3$ and $0.6$, with its NMSE.}
    \label{fig:grid_pol_th30}
\end{figure*}

\begin{figure*}
    \centering
    \includegraphics[width=\linewidth]{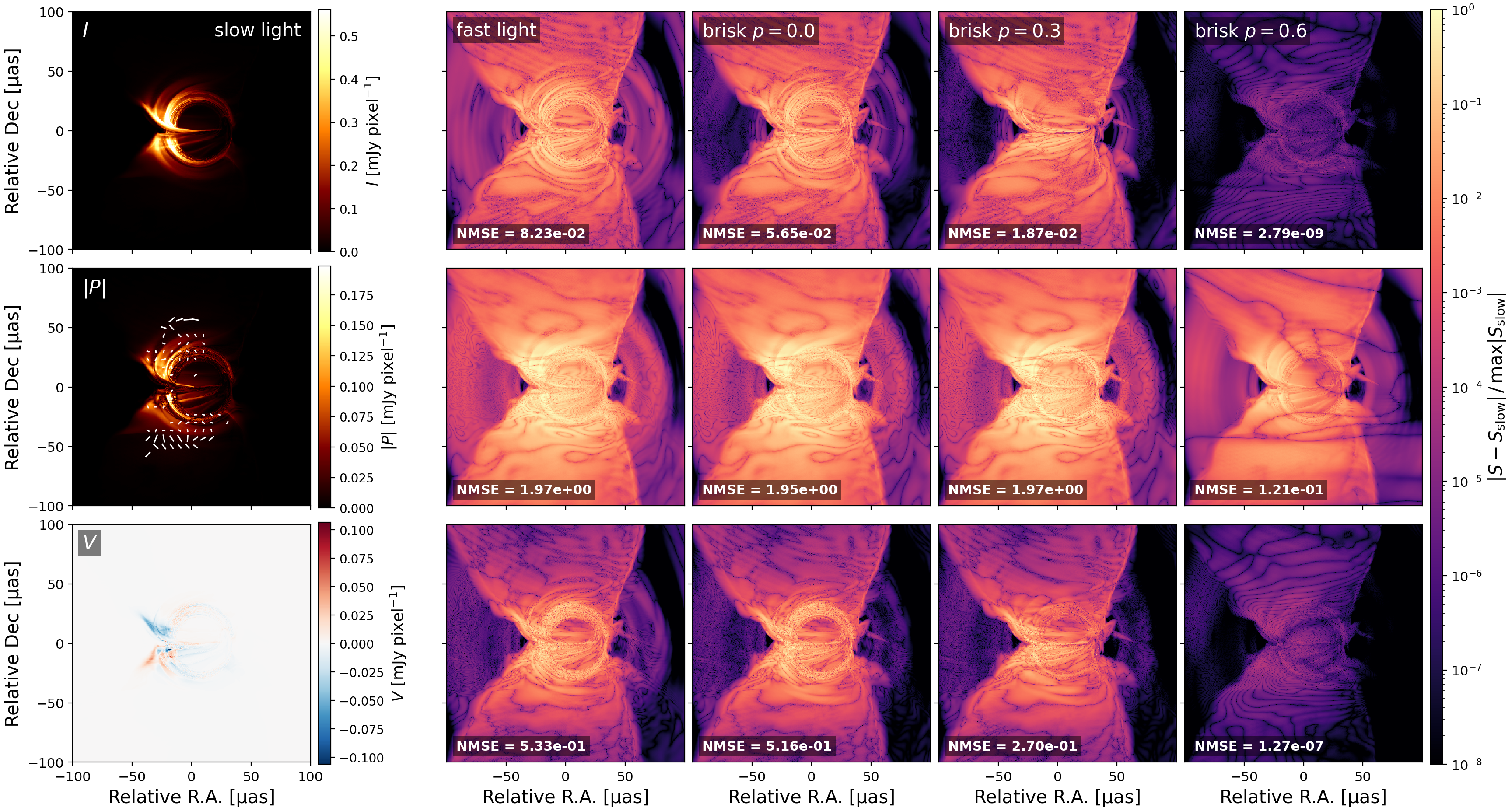}
    \caption{Same as Figure~\ref{fig:grid_pol_th30}, for $\theta_o = 80^\circ$ ($t = 11683.9\,r_g/c$).}
    \label{fig:grid_pol_th80}
\end{figure*}

We now turn to the remaining Stokes parameters and compare them using the same approach as in the previous analysis. The polarized runs use the emissivities of Ref.~\citep{Dexter_2016} (Section~\ref{sec:emissivities}), and we compare their Stokes $I$, the linear polarization $P = Q + iU$ and the circular polarization $V$. Figures~\ref{fig:grid_pol_th30} and~\ref{fig:grid_pol_th80} show frame 500 for slow light, together with the residual $|S - S_{\rm slow}|/\max|S_{\rm slow}|$ of each approximation for $S = I$, $P$ and $V$. The Stokes $I$ residuals behave as in the unpolarized images of Figures~\ref{fig:frame500_th30} and~\ref{fig:frame500_th80}.

\begin{figure*}
    \centering
    \includegraphics[width=\linewidth]{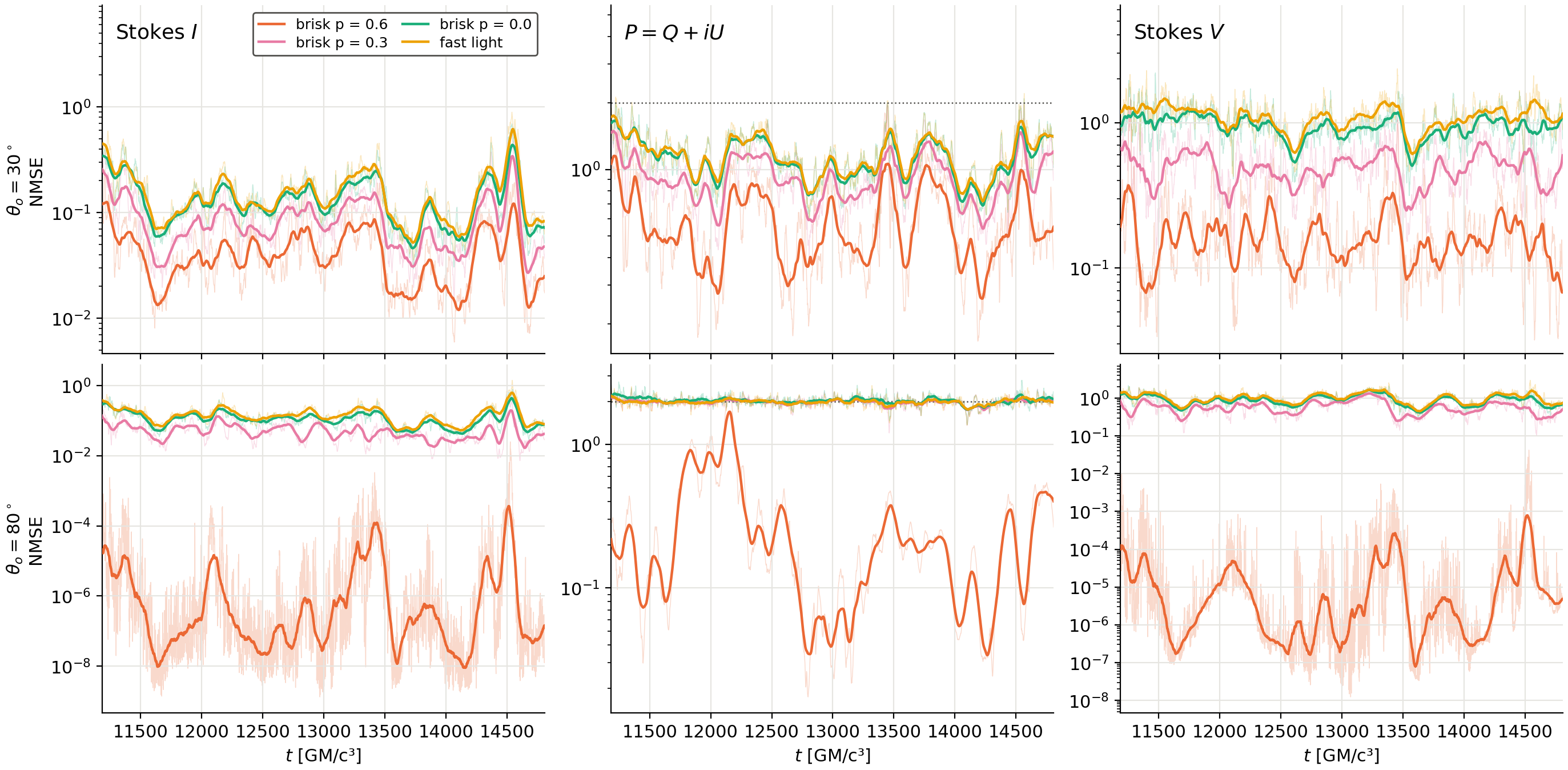}
    \caption{NMSE with respect to slow light as a function of time, for fast light and brisk light with $p = 0$, $0.3$ and $0.6$. Left: Stokes $I$. Middle: linear polarization $P = Q + iU$. Right: circular polarization $V$. Top row: $\theta_o = 30^\circ$. Bottom row: $\theta_o = 80^\circ$. Transparent lines show the per-frame NMSE, and solid lines its running mean over a window of $100\,r_g/c$. The dotted line in the middle panels marks NMSE $= 2$, the value expected for the same $|P|$ and polarization angles uncorrelated with those of slow light.}
    \label{fig:nmse_per_time_pol}
\end{figure*}

For the linear polarization $P$, the NMSE at $\theta_o = 80^\circ$ stays at $\simeq 2$ for fast light and for $p \leq 0.3$ and drops to $0.29$ only at $p = 0.6$, whereas at $\theta_o = 30^\circ$ it decreases gradually, from $1.17$ for fast light to $0.60$ for $p = 0.6$ (Table~\ref{tab:nmse_pol} and Figure~\ref{fig:nmse_per_time_pol}). Even at $p = 0.6$, the NMSE of $P$ is much higher than those of $I$ and $V$. 

To separate the two ways in which $P$ can differ from slow light, namely its strength $|P|$ and its orientation, we write
$P = |P|\,e^{2i\chi}$, where $\chi = \tfrac{1}{2}\arg(Q + iU)$ is the electric-vector position angle (EVPA), and
define the EVPA difference of each pixel with respect to slow light,
\begin{equation}
\Delta\chi = \tfrac{1}{2}\arg\!\left(P\,P_{\rm slow}^{*}\right) \in (-90^\circ, 90^\circ] .
\end{equation}
Since $\arg$ returns the phase of a complex number, $2\Delta\chi$ is the angle between $P$ and $P_{\rm slow}$ in the $QU$ plane. The NMSE of $P$ then reads
\begin{equation}
{\rm NMSE}_P = \frac{\sum |P|^2 + \sum |P_{\rm slow}|^2 - 2\sum |P|\,|P_{\rm slow}|\cos(2\Delta\chi)}{\sum |P_{\rm slow}|^2} ,
\end{equation}
with the sums over pixels. For identical images ${\rm NMSE}_P = 0$. For images with the same $|P|$ but uncorrelated
polarization angles, the cross term averages to zero and ${\rm NMSE}_P = 2$. For the same $|P|$, values above 2 require the polarization vectors to be preferentially anti-aligned in the $QU$ plane, $|\Delta\chi| > 45^\circ$. To isolate the orientation error, we use the rms EVPA difference weighted by the slow-light polarized intensity,
\begin{equation}
\Delta\chi_{\rm rms} = \left( \frac{\sum |P_{\rm slow}|^2\, \Delta\chi^2}{\sum |P_{\rm slow}|^2} \right)^{1/2}.
\end{equation}
For uncorrelated angles, this yields
\begin{equation}
\langle\Delta\chi^2\rangle = \frac{1}{180^\circ} \int_{-90^\circ}^{90^\circ} (\Delta\chi)^2\,d\Delta\chi = \frac{(90^\circ)^2}{3},
\end{equation}
so that $\Delta\chi_{\rm rms} = 90^\circ/\sqrt{3} \simeq 52^\circ$.

\begin{figure}
    \centering
    \includegraphics[width=\columnwidth]{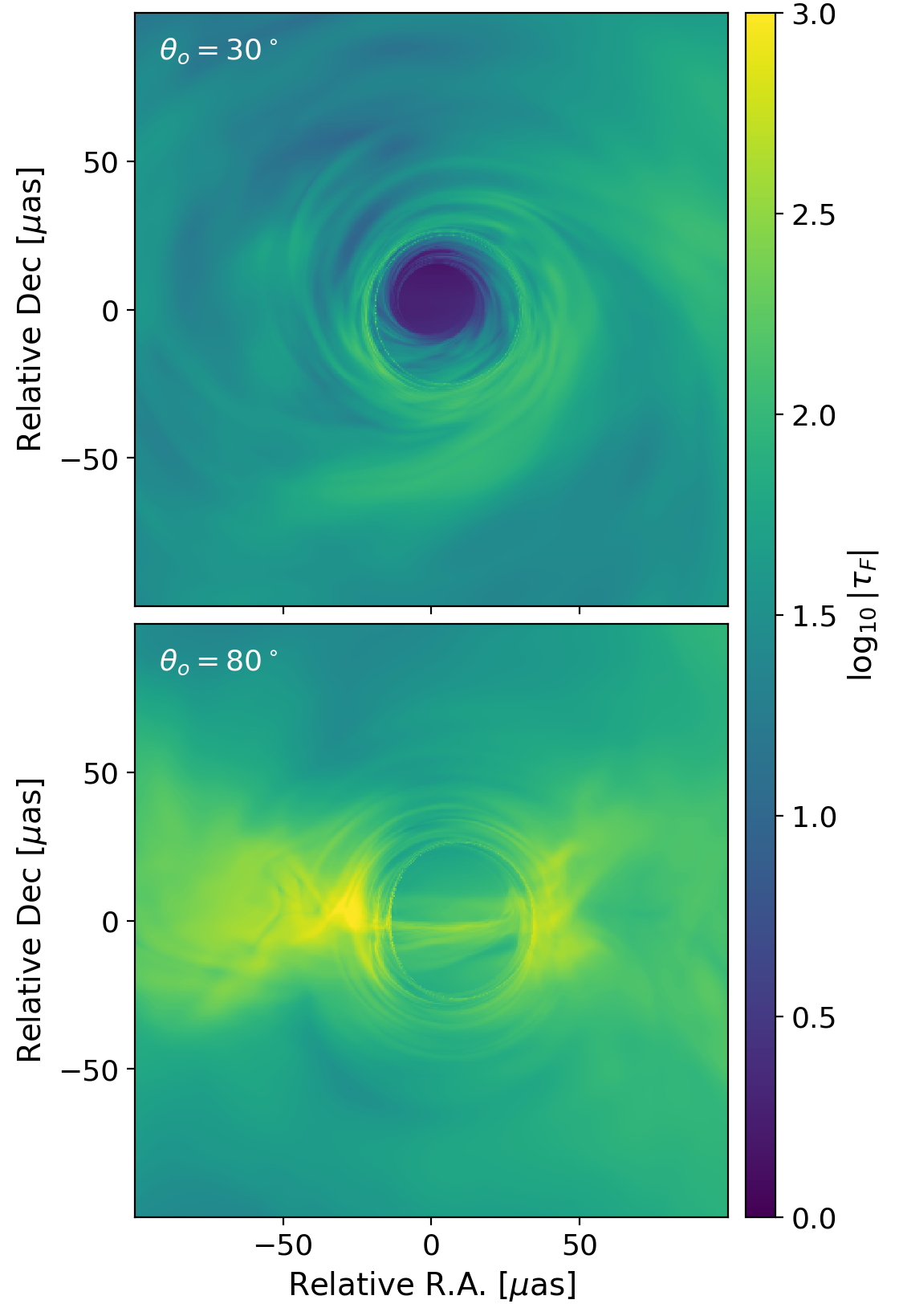}
    \caption{Magnitude of the Faraday depth, $|\tau_F|$, accumulated along each ray, on a logarithmic color scale, for frame 500 at $\theta_o = 30^\circ$ (top, $t = 11684.1\,r_g/c$) and $\theta_o = 80^\circ$ (bottom, $t = 11683.9\,r_g/c$). As shown, $|\tau_F| \gg 1$ over most of the image at both inclinations, and it is largest near the midplane at $80^\circ$.}
    \label{fig:faraday_depth}
\end{figure}

At $\theta_o = 80^\circ$, fast light and brisk light with $p = 0$ and $p = 0.3$ have ${\rm NMSE}_P \simeq 2$ in every frame (Table~\ref{tab:nmse_pol}), and a mean $\Delta\chi_{\rm rms} \simeq 52^\circ$. Their polarized intensity $|P|$ is reproduced much better (NMSE of $|P|$ between 0.17 and 0.34), so the error lies almost entirely in the orientation, meaning that the polarization angles of these approximations are uncorrelated with those of slow light. We attribute this to Faraday rotation. The magnitude of the Faraday depth $\tau_F = \int \rho_{\nu,V}\,ds$ accumulated along each ray (Figure~\ref{fig:faraday_depth}) is much larger than unity at both inclinations, with a median, weighted by $|P_{\rm slow}|^2$, of $\simeq 32$ at $\theta_o = 30^\circ$ and $\simeq 130$ at $80^\circ$. With $|\tau_F| \gg 1$, a small error in the state of the rotating gas changes the polarization angle by a large amount. To quantify how much of the rotation brisk light samples at the wrong time, we weight each radiating step by $|\rho_{\nu,V}|,ds$ instead of its emissivity
(Table~\ref{tab:window_fraction}). The loaded snapshots, however, cover the rotation less well than the emission, because the rotation is spread over a wider range of times. Even at $\theta_o = 80^\circ$ and $p = 0.6$, where nearly all of the emission is covered, about a quarter of the rotation is not. At $\theta_o = 80^\circ$, where the rays run close to the midplane, there is also more rotation, and the part that brisk light misses is read from snapshots further from its time. At $p = 0.6$, the rotation sampled at the wrong time at $80^\circ$ drops sharply, and the angles are recovered. At $\theta_o = 30^\circ$, $P$ improves gradually with $p$. Circular polarization, on which Faraday rotation does not act directly, improves monotonically with $p$, as the total intensity does.

\section{Computational Cost}
\label{sec:benchmark}

In this work, each run used a single node with 48 threads (AMD EPYC 7763) and the CPU version of the code. Table~\ref{tab:benchmark} lists the wall-clock time, the time per frame and the number of simulation snapshots each frame holds in memory, for both inclinations.

\begin{table*}
  \centering
  \caption{Performance of each mode for the polarized $420 \times 420$ frames on one node with 48 threads (AMD EPYC 7763), for $\theta_o = 30^\circ$ / $80^\circ$. The time per frame is the wall time divided by the number of frames, start-up included. Snapshots per frame is the number of GRMHD snapshots held in memory for each frame, and snapshot memory is their total size, $\simeq 0.5$~GB per snapshot.}
  \label{tab:benchmark}
  \begin{tabular}{lcccc}
  \hline
  Mode & Wall time [h] & Time per frame [s] & Snapshots per frame & Snapshot memory [GB] \\
  \hline
  Slow light      & $20.2$ / $20.8$ & $22.3$ / $22.4$ & 3       & 1.4 \\
  Brisk $p = 0.6$ & $11.3$ / $12.5$   & $11.3$ / $12.4$   & 33 / 89 & 15.5 / 41.8 \\
  Brisk $p = 0.3$ & $11.4$ / $11.3$   & $11.3$ / $11.2$   & 17 / 29 & 8.0 / 13.6 \\
  Brisk $p = 0$ & $11.4$ / $11.3$   & $11.3$ / $11.2$   & 6 / 6   & 2.8 / 2.8 \\
  Fast light      & $11.3$ / $11.7$   & $11.2$ / $11.6$   & 1       & 0.5 \\
  \hline
  \end{tabular}
\end{table*}

Most of the cost of a frame lies in the polarized transfer along the stored geodesics, $\simeq 8$--$9\,\mathrm{s/frame}$ in every prescription, while reading snapshots adds $\simeq 2$--$3\,\mathrm{s/frame}$. Because consecutive frames share most of their snapshots, brisk light reads on average one new snapshot per frame, the same as fast light, independently of $p$. Brisk light therefore runs at the speed of fast light, $\simeq 11$--$12\,\mathrm{s}$ per frame, about twice as fast as slow light, which takes $\simeq 22\,\mathrm{s}$ per frame, and its cost depends only weakly on $p$.

Larger values of $p$ come at a cost in memory, since the number of snapshots held per frame grows with both $p$ and inclination. At $p = 0$, both inclinations require 6 snapshots per frame. At $p = 0.6$, this number rises to 33 for $\theta_o = 30^\circ$ and to 89 for $\theta_o = 80^\circ$, where the crossing times of the direct image span $\sim 180\,r_g/c$ (Figure~\ref{fig:crossing_times}).

This comparison is, however, specific to the \texttt{Jipole} implementation of slow light, which follows \texttt{ipole}. In this implementation, we keep open at the same time all the images whose rays are still crossing the emitting region, and advance every ray of every open image through the time interval spanned by the three snapshots held in memory, before loading the next snapshot and discarding the oldest. Running brisk light with $p = 1$ instead yields slow light rendered one image at a time, at nearly the cost per frame of brisk light with $p = 0$, but with every snapshot sampled by the rays of an image held in memory at once, similarly to the slow-light implementation of \texttt{Blacklight} \citep{White_2022}. The price is again memory, where in our setup each image samples $\simeq 280$ snapshots ($\simeq 140\,\mathrm{GB}$), and for larger or higher-resolution simulations holding them all at once can become unfeasible.

Beyond the speed gain, another computational advantage of brisk light in our implementation is that each frame is independent. Any frame can be rendered without computing the preceding ones, so a movie can be split across many nodes with no overhead other than reloading the snapshots, interrupted runs resume where they stopped, and the frame cadence is not tied to the snapshot cadence. Slow light, by contrast, must evolve all frames sequentially through the simulation. This sequential evolution is a property of our slow-light implementation, not of slow light itself. A slow-light renderer that works one image at a time, such as in \texttt{Blacklight} \citep{White_2022}, also renders frames independently, at a higher memory cost.

\section{Lensing Echoes in Two-Point Correlations}
\label{sec:correlations}

The light curves and images of Section~\ref{sec:comparison} test brisk light frame by frame. In this section, we study how well brisk light preserves the spatiotemporal information of black hole movies.

\subsection{Correlations of Intensity Fluctuations}

Given a black hole movie (time-dependent series of images), i.e., a map of intensity as a function of time and observer screen (Cartesian) coordinates, $I(t,x,y)$, it is possible to compute the (normalized) two-point correlation function,
\begin{align}
    \mathcal{C}(T,x,y,x',y') = \frac{\langle \Delta I(t,x,y) \Delta I(t-T,x',y') \rangle}{\sigma[\Delta I(t,x,y)] \sigma[\Delta I(t,x',y')]} \, ,
\end{align}
where $\Delta I(t,x,y) = I(t,x,y) - \langle I(t,x,y) \rangle$ is the intensity fluctuation, and $\sigma$ is the standard deviation \citep{hadar_2021,Bezd_kov__2026}. Certain features in this correlation function, if identifiable, are direct probes of the black hole properties. Specifically, the direct image of an emission event appearing at some screen position  $(x', y')$ is correlated with the secondary image (light echo), say, appearing with a time lag $T$ at $(x,y)$. Therefore, a correlation enhancement---local maximum of $\mathcal{C}$---is expected at $(T,x,y,x',y')$.  
When using brisk light to compute the movie, a question arises: how well are the correlation map and its echo signatures preserved with different brisk-light prescriptions? 
Furthermore, how well is the information maintained for different inclination angles?

\begin{figure*}[t]
  \centering
  \includegraphics[width=\linewidth]{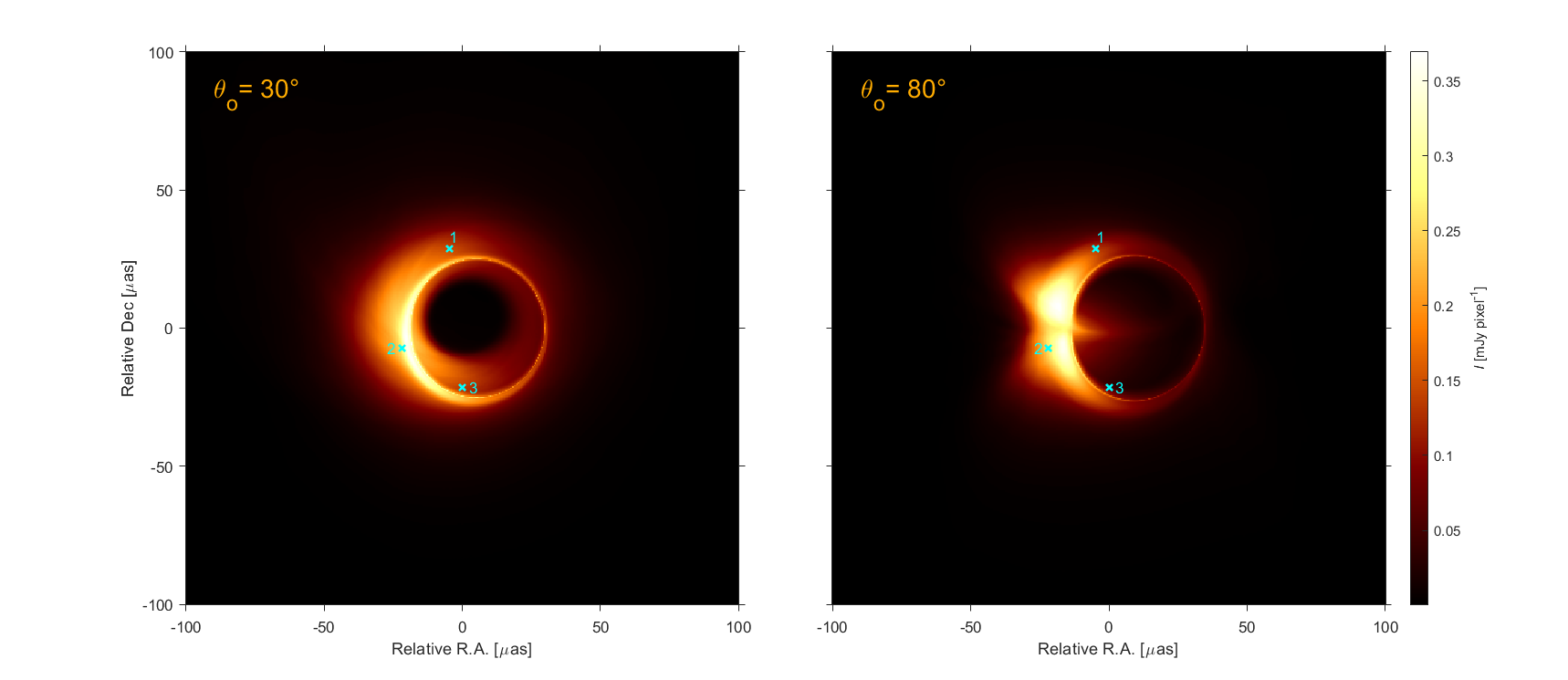}
  \caption{Positions of the chosen fixed points $(x',y')$ used in the correlation analysis, superimposed on the time-averaged images derived from the slow-light movies with $\theta_o=30^\circ$ (left) and $\theta_o=80^\circ$ (right). The points are labeled 1--3, as pts.~\#1--\#3 in Figures~\ref{corr:pt1_incl30} and~\ref{corr:pt1_incl80}.}\label{corr:ex}
\end{figure*}

To answer these questions, we performed a comparative analysis of correlation maps produced from slow-light, fast-light, and three brisk-light (with $p=0$, $p=0.3$, and $p=0.6$) movies using methods similar to those developed in Ref.~\cite{bezděková_2026}. To visualize the correlation maps, we chose three (arbitrary) points on the observer's screen $(x',y')$ to fix as the earlier of the two points in $\mathcal{C}(T,x,y,x',y')$ and calculated their correlations as a function of the position of the later point $(x,y)$ and its time lag $T$. The screen positions of these three points, superimposed on the time-averaged images of Stokes $I$ from the slow-light movies for the two inclinations we studied, are shown in Figure~\ref{corr:ex}.

After calculating the correlation functions for a certain movie and choice of fixed point, we searched for local correlation maxima arising from extremely lensed, secondary images (echoes) that are correlated with the primary image. To automate this search across the full $(T,x,y)$ space, we restrict it with two expectations. First, in the case of small inclinations and equatorial sources, the time lag between the primary and first secondary rays is $\sim15~r_g/c$ and therefore the first lensing peak is predicted to appear around the same lag value \cite{hadar_2021}. Second, for large inclinations and the present spin, time delays larger than $\sim 30~r_g/c$ are not expected \cite{Gralla_Lupsasca_2020}.

We therefore searched for the lensing peak in the lag domain in the interval $0<T<40~r_g/c$. Regarding the spatial domain, in the case of a Schwarzschild black hole the position of the secondary image on the observer's screen would be shifted by exactly $\varphi=180^\circ$ around the ring relative to the primary image. For a Kerr black hole this is not true anymore. For small inclinations, the secondary image will be located close to, but not exactly at, an angular shift of $\varphi=180^\circ$. We defined a search region on the screen (magenta in Figures~\ref{corr:pt1_incl30}--\ref{corr:pt1_incl80}), with tunable angular ($\pm\delta \varphi$) and radial extent, centered around $\varphi=180^\circ$ in the angular direction and the critical curve in the radial direction. The widths were varied in order to verify that the detected maximum is independent of the definition of the region. We refer to the point where the local correlation maximum appears as the lensing point. Lensing points inferred from correlation maps of different movies with the same inclination were compared with the theoretical predictions (for equatorial point sources) in both the spatial and temporal domains.

\subsection{Low Inclination (\texorpdfstring{$\theta_o = 30^\circ$}{30 deg})}

\begin{figure*}[t]
  \centering
  \includegraphics[width=1\textwidth]{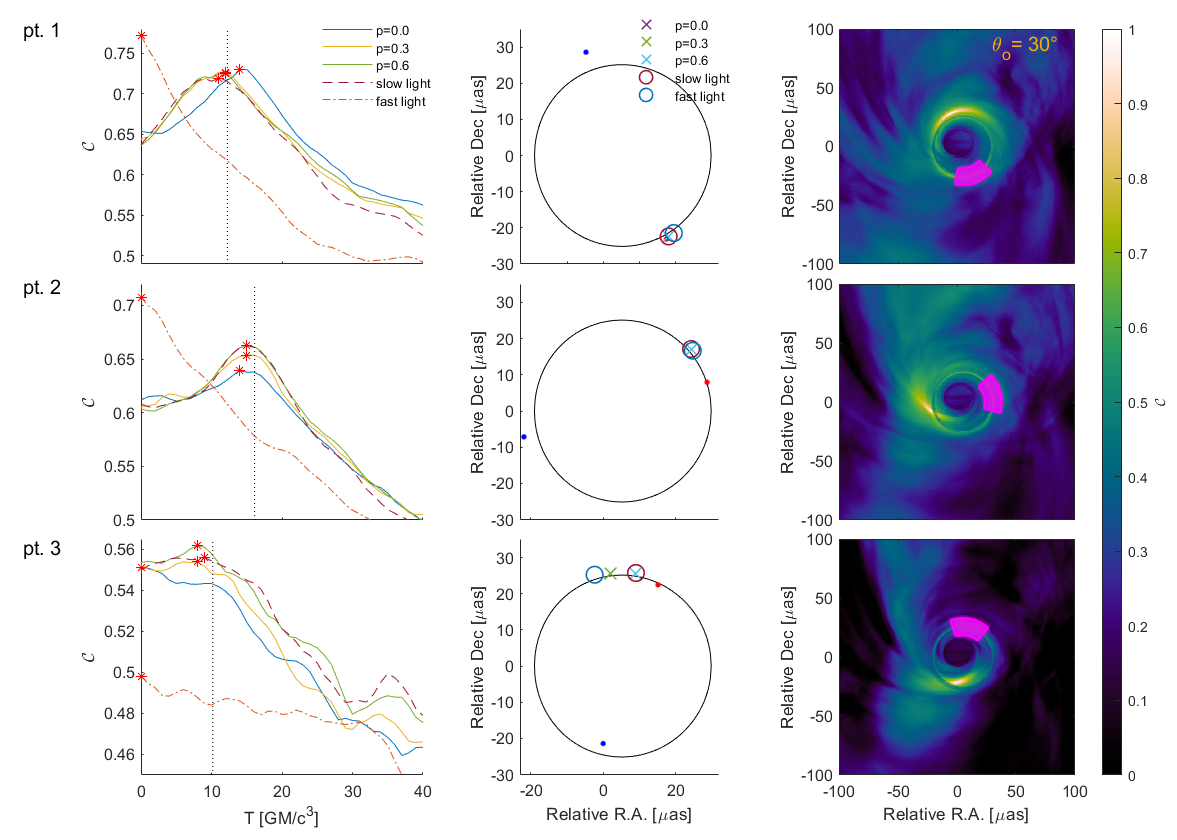}
  \caption{Comparison of the lensing points corresponding to fixed pts.~\#1--\#3, identified from correlation maps of different movies with $\theta_o=30^\circ$. Left: Maximum correlations in the lensing region as a function of $T$. The solid curves show profiles obtained from brisk-light movies, while the dashed and dashed-dotted curves correspond to slow-light and fast-light movies, respectively. The red stars mark the local maxima positions. The dotted vertical line indicates the theoretical prediction for the time lag between the primary and secondary rays for an equatorial point source. Middle: Spatial positions of maximum correlation in the lensing region on the observer's screen. The crosses correspond to brisk-light movies, while circles show points obtained from the slow-light and fast-light movies. The blue and red points show the locations of the fixed point and theoretical prediction for the secondary image, respectively. The black curve shows the theoretical critical curve. Right: Correlation map obtained from a slow-light movie at $T=0~r_g/c$ and the corresponding lensing region (area in magenta).}\label{corr:pt1_incl30}
\end{figure*}

The results derived for the three chosen points shown in Figure~\ref{corr:ex}, from the movies of inclination $\theta_o=30^\circ$ are shown in Figure~\ref{corr:pt1_incl30}. For this inclination, the lensing region was initially defined such that $\delta\varphi=\pm\pi/6$ and its radial width corresponds to $\pm15$~px from the critical curve. We then verified that the peak location is insensitive to variations of these parameters.

Within the brisk-light movies, there is generally a good agreement with both the theoretical values and the slow-light-inferred time lags. Depending on the value of $p$, the general correlation profile across the temporal domain changes, but the maxima appear close to the slow-light value in the overwhelming majority of cases. 
As expected, brisk-light movies with larger $p$ 
have correlation profiles which are closer to the slow-light results.
As for the spatial position, all numeric prescriptions for calculating the black hole movie return comparable results. This is expected, since the prescriptions differ only in the time at which the flow is sampled. The offset of the lensing point from the predicted position comes mainly from the astrophysical correlation, which peaks at $T=0~r_g/c$ and extends to larger $T$, where it overlaps with the lensing peak. The size of the offset depends on the position of the fixed point.

The results obtained for slow-light and fast-light movies are in good agreement with correlation outputs discussed in Ref.~\cite{Bezd_kov__2026}. There, it was shown that while slow-light correlations provide both spatial and temporal information on echo location, fast-light correlations can only reliably return the spatial echo position, because fast light shifts the lensing correlation peak toward zero lag. At $T=0~r_g/c$, astrophysical and lensing effects mix in the fast-light correlations, which tends to raise the correlation but can also suppress it, as in the bottom row of Figure~\ref{corr:pt1_incl30}, where the fixed point lies closer to the inner shadow.

\subsection{High Inclination (\texorpdfstring{$\theta_o = 80^\circ$}{80 deg})}

\begin{figure*}[t]
  \centering
  \includegraphics[width=1\textwidth]{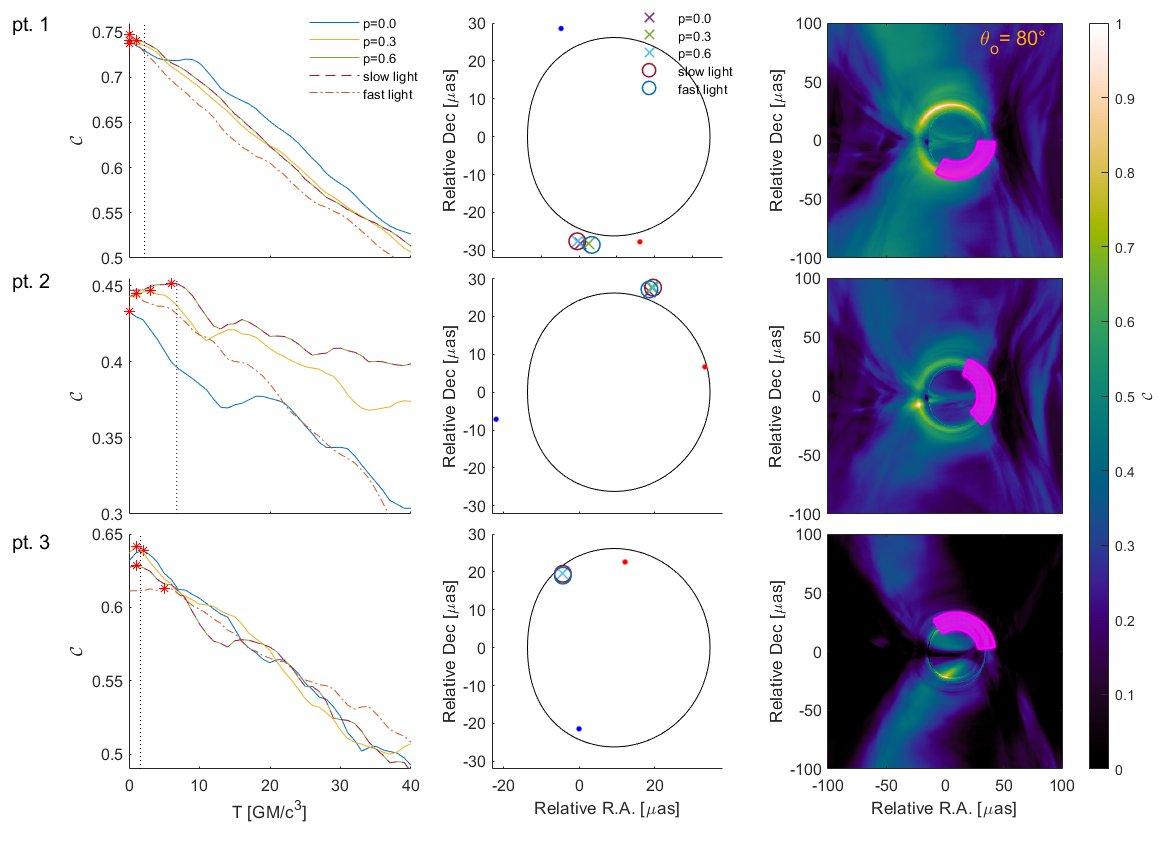}
  \caption{Same as Figure~\ref{corr:pt1_incl30}, but for $\theta_o=80^\circ$.} \label{corr:pt1_incl80}
\end{figure*}

For larger inclination angles, some features of the correlation structure are qualitatively different.
The results obtained for movies with $\theta_o=80^\circ$ for the chosen fixed points are shown in Figure~\ref{corr:pt1_incl80}. 
Here we defined the lensing region such that $\delta\varphi=\pm\pi/3$ and its radial width corresponds to $\pm15$~px from the critical curve. 

Generally, for large inclinations, the time lag between the primary and secondary images of near-equatorial sources 
can significantly deviate from $15~r_g/c$. In fact, for our chosen example points $T$ tends to be shorter (see dotted vertical lines in Figure~\ref{corr:pt1_incl80}). As a result, the astrophysical correlation lobe (peaking at $T=0~r_g/c$) may substantially overlap with the lensing peak. Similarly, in the spatial domain the overlap with the astrophysical peak tends to draw the screen position of the lensing peak closer to the primary point. Both effects are apparent in Figure~\ref{corr:pt1_incl80}.

In all our examples, the correlation profiles of the slow-light and $p=0.6$ brisk-light movies closely coincide, whereas those of movies with lower $p$ can depart from them, much more than at $\theta_o=30^\circ$. Table~\ref{tab:window_fraction} quantifies this behavior: at $\theta_o=80^\circ$, the snapshots loaded for $p=0.6$ sample $100\%$ of the emission-weighted $n=1$ steps and $93.7\%$ of the $n=2$ steps exactly, against $80.2\%$ and $21.8\%$ for $p=0.3$, and $10.0\%$ and $5.5\%$ for $p=0$. At $\theta_o=30^\circ$, by contrast, even brisk light with $p=0$ retains the lags of the lensing echoes (Figure~\ref{corr:pt1_incl30}), which fast light does not recover. We leave a systematic analysis of the high-inclination correlations, with more fixed points, to future work. 

\section{Discussion and Conclusions}
\label{sec:conclusions}

In this work, we have implemented brisk light \citep{Rojas_Paternina_2026} in \texttt{Jipole}~\citep{Naethe_Motta_2025} and tested it for the first time on a GRMHD simulation, a magnetically arrested flow scaled to Sgr~A* and imaged at 230~GHz at $\theta_o = 30^\circ$ and $80^\circ$, comparing it with fast and slow light in total intensity, polarization, and two-point correlations. Brisk light loads, for each lensing band, only the snapshots spanning a time window that holds a fraction $p$ of the band's crossing times, and evaluates every integration step at its own time from the loaded snapshots. Its direct image is anchored to the reference time of fast light, so that the two prescriptions share a single clock and differ only in how they treat the delays between and within bands.

With this common clock, we have shown that the accuracy of brisk light in total intensity improves monotonically with $p$ at both inclinations. For $p = 0.6$, the mean relative error of the light curve with respect to slow light is $2.84\%$ at $\theta_o = 30^\circ$ and below $0.01\%$ at $\theta_o = 80^\circ$, and the mean NMSE of the images is $0.048$ and $8.6\times10^{-5}$, respectively, against $0.17$ for fast light at both inclinations. Even at $p = 0$, which loads the snapshots at each band's own delay, brisk light reproduces the images with a lower NMSE than fast light, but gives a less accurate light curve by overestimating the mean flux by $\simeq 1\%$ at $\theta_o = 30^\circ$ and $\simeq 3\%$ at $\theta_o = 80^\circ$, and producing a mean relative error of $4.5\%$ and $5.8\%$, against $4.0\%$ and $4.4\%$ for fast light. We have argued that this excess arises because steps between the reference times of two bands read an interpolation between snapshots $10$--$20\,r_g/c$ apart, so that emitting and absorbing gas are not sampled consistently and part of the self-absorption is lost. The light-curve error decreases as the windows widen.

At $p = 0.6$, the NMSE is almost three orders of magnitude lower at $\theta_o = 80^\circ$ than at $30^\circ$, because of the viewing geometry. Near edge-on, rays cross the midplane at different distances along the line of sight, so the crossing times of the direct image spread over $\sim 180\,r_g/c$, and the snapshots loaded for $p = 0.6$ sample $99.9\%$ of the emission-weighted steps exactly, against $63.4\%$ at $30^\circ$ (Table~\ref{tab:window_fraction}). Hence $p$ sets the accuracy for a given geometry, but its memory cost grows with the spread of crossing times.

Covering the emission is not sufficient for linear polarization, whose angle is also set by Faraday rotation along the ray. At $\theta_o = 80^\circ$, where the Faraday depth is large, fast light and brisk light with $p \leq 0.3$ reproduce the polarized intensity $|P|$ to an NMSE of $0.17$--$0.34$, but their polarization angles are uncorrelated with those of slow light, with an rms difference of $\simeq 52^\circ$, the value expected for random angles. Only $p = 0.6$ recovers the angles, to within $\simeq 15^\circ$. At $\theta_o = 30^\circ$, where the Faraday depth is smaller, the angle error decreases gradually, from $36^\circ$ for fast light to $24^\circ$ for $p = 0.6$. Circular polarization, on which Faraday rotation does not act directly, improves with $p$ as the total intensity does.

The timing of the lensed emission also determines the echoes in the two-point correlations of the movies. At $\theta_o = 30^\circ$, for the three screen points we examined, the brisk-light echo lags agree with those of slow light and with the prediction for an equatorial point source in the large majority of cases, for every $p$, whereas fast light recovers the screen position of the echo but not its lag. Even at $p = 0$, brisk light therefore retains part of the temporal information of the lensed images. At $\theta_o = 80^\circ$, by contrast, where the echo overlaps with the astrophysical correlation peak at zero lag, only the correlation profiles of $p = 0.6$ coincide with those of slow light.

In our implementation, these gains do not cost time. A brisk-light frame takes $\simeq 11$--$12$~s, similar to a fast-light frame and about half as long as a slow-light one, nearly independently of $p$, because each frame reads on average one new snapshot. What grows with $p$ is memory, from 6 snapshots per frame at $p = 0$ to 33 at $p = 0.6$ for $\theta_o = 30^\circ$ and 89 for $\theta_o = 80^\circ$. The factor of two depends on our slow-light implementation, which follows \texttt{ipole} and advances all open images together. Rendering slow light one image at a time, as brisk light with $p = 1$ does, would be about as fast, but would hold $\simeq 280$ snapshots ($\simeq 140$~GB) per image. The advantage of brisk light is therefore control rather than speed, whereas $p$ sets how many snapshots each frame depends on, between 6 and $\simeq 280$, and frames can be rendered independently.

These conclusions rest on a single MAD simulation, two inclinations and one electron-temperature prescription. Since MAD flows are more variable than SANE flows, we expect brisk light to approximate slow light at least as well in SANE simulations, where the source changes less over the delay spread of each band \citep{Rojas_Paternina_2026}. Jet-dominated emission, where the plasma moves relativistically and fast light does not hold \citep{Tsunetoe_2026}, is a more demanding test and may require grouping the rays other than by midplane crossings. If the angles at $\theta_o = 80^\circ$ require $p = 0.6$ because of the large Faraday depth, as we have argued, the required $p$ should also grow with $R_{\rm high}$, which cools the disk electrons and strengthens Faraday rotation. Repeating the comparison for several values of $R_{\rm high}$ would test this. Finally, setting each window width from the source correlation time \citep{Rojas_Paternina_2026} should give a more uniform accuracy across inclinations, at a cost set by the variability of the source rather than by the viewing geometry.

The viewing geometry also limits our analysis of the lensing echoes. Near edge-on, where they overlap with the zero-lag peak, we have sampled them with three fixed points only. The echoes remain visible in simulated movies blurred to the resolution of next-generation ground-based VLBI arrays, although that analysis used a single simulation and modeled neither instrumental noise nor incomplete Fourier coverage \citep{Bezd_kov__2026}. The effect of a realistic movie cadence, segmentation and duration on the correlation analysis is discussed in Ref.~\citep{bezděková_2026}. Testing whether the echo lags survive noise and incomplete Fourier coverage requires long movies of many simulations, currently computed largely with fast light \citep{Wong_2022}. In our implementation, brisk light produces such movies at the per-frame cost of fast light while retaining, to a degree set by $p$, the lensing delays that fast light removes.

\begin{acknowledgments}

We thank Cora Prather for helpful discussions and comments. P. N. M. was supported by FAPESP (Fundação de Amparo à Pesquisa do Estado de São Paulo) under grants 2023/15835-2 and 2026/02386-3. This work used Delta at NCSA through allocation PHY250091 from the Advanced Cyberinfrastructure Coordination Ecosystem: Services $\text{\&}$ Support (ACCESS) program, which is supported by U.S. National Science Foundation grants $\text{\#2138259}$, $\text{\#2138286}$, $\text{\#2138307}$, $\text{\#2137603}$, and $\text{\#2138296}$. B. B. is supported by the Simons Foundation (MP-SCMPS-00001470). The computations that led to the results presented in this work were partially performed on the Hive computer cluster at the University of Haifa, which is partly funded by ISF
grant 2155/15. Anthropic Opus 5.5 was used to assist with language improvements and partial code development. All AI-assisted outputs were reviewed and verified by the authors, who take full responsibility for the content and results of this manuscript.

\end{acknowledgments}

\bibliographystyle{utphys}
\bibliography{refs}

\end{document}